\documentclass[aps,prl,reprint,superscriptaddress]{revtex4-2}
\usepackage{graphicx}

\usepackage{amsmath}

\begin{document}
\title{Critical Amplification of Viscoelastic Response near Yielding in Amorphous Solids: A~Single-Mode Origin}
\author{Fumiaki Nakai}
\email[Contact author: ]{fumiaki.nakai@ess.sci.osaka-u.ac.jp}
\affiliation{Department of Earth and Space Science, The University of Osaka, 1-1 Machikaneyama, Toyonaka, 560-0043, Osaka, Japan}
\author{Michio Otsuki}
\affiliation{Institute of Science and Engineering, Shimane University, 1060 Nishikawatsu-cho, Matsue, Shimane 690-8504, Japan}
\begin{abstract}
Amorphous solids can lose mechanical stability as a single vibrational mode softens. How does this microscopic change affect macroscopic viscoelasticity? We simulate frictionless particle packings under small oscillatory stresses. As yielding approaches, the strain amplitude and phase lag increase at low frequencies, and the peak in loss compliance shifts to lower frequencies. We observe these changes under shear in different directions and under compression. We establish the critical scaling of these responses and identify a single slow relaxation mode as their common microscopic origin.
\end{abstract}
\maketitle
Plasticity and failure are fundamental mechanical phenomena across materials science, geotechnical engineering, and granular physics. They take diverse forms, including crack propagation in brittle materials~\cite{Griffith1921}, slope failure in soils~\cite{Iverson2000}, intermittent slip in granular layers~\cite{Nasuno1998}, and yielding in crystals under shear~\cite{Mouhat2014,Wang1993,Nakai2026}. These phenomena are closely linked to the loss of mechanical stability under external loading~\cite{Hill1958,Maloney2004,Maloney2006,Xu2017}. In particulate systems, such instabilities have been studied by analyzing the vibrational modes of force-balanced states~\cite{Malandro1999,Maloney2004,Maloney2006}. In crystals under shear, yielding can involve the simultaneous softening of many vibrational modes along an acoustic branch~\cite{Nakai2026}. In amorphous solids, by contrast, the softening of just one of the many vibrational modes can trigger a plastic event~\cite{Maloney2004,Maloney2006,Dasgupta2012,Xu2017}.

Linear viscoelastic measurements provide a form of mechanical spectroscopy that connects microscopic dynamics to macroscopic rheology~\cite{Doi1986,Larson1999}. In amorphous solids, the complex modulus can be expressed as a sum of contributions from individual vibrational or relaxation modes~\cite{Lemaitre2006,Tighe2011,Baumgarten2017,Mizuno2025}. Near the jamming transition, for example, anomalous viscoelastic behavior has been linked to an excess of low-frequency vibrational modes~\cite{Tighe2011,Hara2025,Mizuno2025}. Together with studies of single-mode softening in amorphous solids~\cite{Maloney2004,Maloney2006,Dasgupta2012,Xu2017}, these findings raise questions. Does macroscopic viscoelasticity exhibit critical behavior near a mechanical instability? If so, how is this behavior related to the softening of a single mode?

Here we combine simulations and theory to investigate the linear viscoelastic response of frictionless particle packings near a mechanical instability. We increase the shear stress stepwise at constant mean pressure and calculate the complex compliance of force-balanced states in response to a small oscillatory shear stress. As the instability is approached, we find that the strain amplitude and phase lag increase at low frequencies, and the peak in the loss compliance shifts to lower frequencies. We show that a single mode whose relaxation rate vanishes at the instability accounts for these observations and derive the critical scaling of the complex compliance. Remarkably, as the instability is approached, the loss peaks for shear in different directions and for volumetric compression converge to a common frequency.

\noindent\textit{Model and protocol}.\textemdash{}We consider a three-dimensional amorphous solid composed of frictionless spheres under periodic boundary conditions. Particles in contact interact through a Hertzian repulsive force and a viscous force proportional to their relative normal velocity. We increase the static shear stress \(\sigma\) in the \(xz\) direction stepwise while keeping the mean pressure \(p\) constant and the shear stresses in the \(xy\) and \(yz\) directions at zero [Fig.~\ref{fig:protocol}(a)]. We denote the critical stress at which the system loses mechanical stability by \(\sigma_c\) and define the distance to the instability as \(\Delta\sigma=\sigma_c-\sigma\).

At each loading step, we determine the particle configuration and the shape of the periodic cell such that the net force on each particle vanishes and the internal stress satisfies the prescribed pressure and shear stress conditions. We then consider the response of the force-balanced states to a small oscillatory shear stress [Fig.~\ref{fig:protocol}(b)]. The shear stress at time \(t\) is given by
\begin{equation}
    \sigma_{xz}(t)=\sigma+\delta\sigma_{xz}(t)=\sigma+\hat{\sigma}\sin\omega t.
    \label{eq:oscillatory-stress}
\end{equation}
We vary the angular frequency \(\omega\) while keeping the stress amplitude \(\hat{\sigma}\) constant. In the linear regime, the steady-state strain response takes the form \(\delta\gamma_{xz}(t)=\hat{\gamma}(\omega)\sin[\omega t-\delta(\omega)]\) [Fig.~\ref{fig:protocol}(e)], where \(\hat{\gamma}(\omega)\) is the strain amplitude and \(\delta(\omega)\) is the phase lag relative to the applied stress. The complex compliance is then given by
\begin{equation}
    J^*(\omega)=\frac{\hat{\gamma}(\omega)}{\hat{\sigma}}e^{-i\delta(\omega)}
    =J'(\omega)-iJ''(\omega),
    \label{eq:complex-compliance}
\end{equation}
where \(J'\) and \(J''\) are the storage and loss compliances, respectively.

\begingroup
\setlength{\dbltextfloatsep}{7pt plus 2pt minus 1pt}
\begin{figure*}[t]
    \centering
    \includegraphics[width=\textwidth]{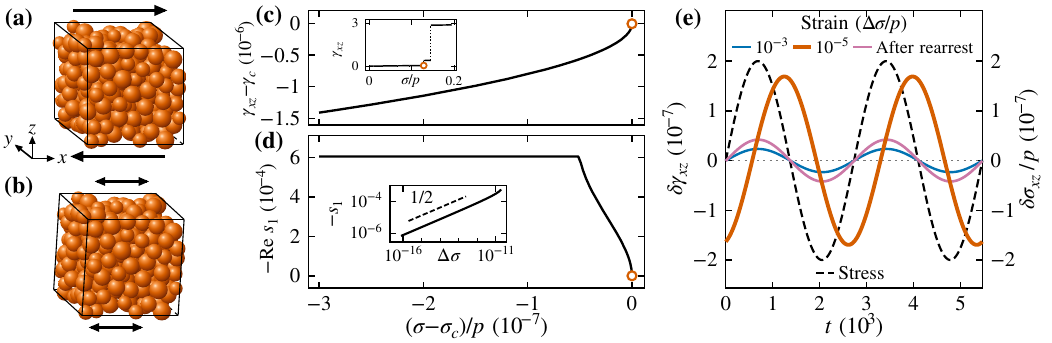}
    \setlength{\abovecaptionskip}{2pt}\linespread{0.92}\selectfont
    \caption{Simulation protocol. Schematics of (a) shear loading and (b) oscillatory shear. Under periodic boundary conditions, we increase the static shear stress \(\sigma\) in the \(xz\) direction stepwise while keeping the mean pressure \(p=-\mathrm{tr}\,\boldsymbol{\sigma}/3\) constant and the \(xy\) and \(yz\) shear stresses at zero. We superimpose a small oscillatory shear stress on the static shear stress in selected force-balanced states. (c) Shear strain relative to its value \(\gamma_c\) at the instability, plotted against \((\sigma-\sigma_c)/p\). The inset shows the stress--strain curve over the entire loading path. The orange circle marks the instability of interest. (d) Minimum relaxation rate \(-\mathrm{Re}\,s_1\) of the coupled particle and cell dynamics versus \((\sigma-\sigma_c)/p\). The rate drops toward zero just before the strain jump. The inset shows a log--log plot of the relaxation rate \(-s_1\) versus the stress difference \(\Delta\sigma=\sigma_c-\sigma\) for real, negative \(s_1\). The dashed line indicates the scaling \(-s_1\propto(\Delta\sigma)^{1/2}\). (e) Oscillatory shear stress \(\delta\sigma_{xz}/p\) (black dashed line, right axis) and the resulting strain response \(\delta\gamma_{xz}\) (left axis) at an angular frequency \(\omega=2.300\times10^{-3}\) and a normalized stress amplitude \(\hat{\sigma}/p=2\times10^{-7}\). The blue and orange solid lines show the strain responses at \(\Delta\sigma/p=10^{-3}\) and \(10^{-5}\), respectively, and the pink solid line shows the response after rearrest (\(\Delta\sigma/p\simeq-10^{-6}\)). Near the instability (\(\Delta\sigma/p=10^{-5}\)), both the strain amplitude \(\hat{\gamma}\) and the phase lag \(\delta\) relative to the applied stress increase.}
    \label{fig:protocol}
\end{figure*}

\noindent\textit{Mechanical instability and viscoelastic response}.\textemdash{}As the shear stress increases, the system repeatedly loses mechanical stability and undergoes particle rearrangements. Figure~\ref{fig:protocol}(c) shows how \(\gamma_{xz}-\gamma_c\) varies with \((\sigma-\sigma_c)/p\) just before the strain jump marked by the orange circle. Here, \(\gamma_c\) is the limiting strain as \(\sigma\) approaches \(\sigma_c\) from below. The slope steepens as the instability is approached. The inset shows the entire loading path, along which \(\gamma_{xz}\) increases monotonically through a succession of smooth increases and discontinuous jumps.

To characterize the loss of mechanical stability, we analyze the eigenvalues of the linearized equations of motion. Under stress control, this analysis must account for the deformation of the periodic cell~\cite{DagoisBohy2012,Goodrich2014}. We therefore linearize the coupled equations of motion for the particles and the cell about each force-balanced state and compute the eigenvalues \(s_n\) of the resulting time-evolution matrix. These eigenvalues are generally complex, and \(-\mathrm{Re}\,s_n\) gives the relaxation rate of the \(n\)th mode in a mechanically stable state [see Supplemental Material (SM), Secs.~S2--S4]. Figure~\ref{fig:protocol}(d) shows the minimum relaxation rate \(-\mathrm{Re}\,s_1\) as a function of \((\sigma-\sigma_c)/p\). This rate drops toward zero just before the strain jump. Sufficiently close to the instability, \(s_1\) is real and negative, and the relaxation rate follows the scaling law \(-s_1\propto(\Delta\sigma)^{1/2}\) [inset of Fig.~\ref{fig:protocol}(d)].

How does the macroscopic viscoelastic response change as the system approaches a mechanical instability? We probe three force-balanced states with the oscillatory shear stress defined in Eq.~\eqref{eq:oscillatory-stress}, using the same amplitude and angular frequency in all three cases. Figure~\ref{fig:protocol}(e) shows the normalized oscillatory stress \(\delta\sigma_{xz}/p\) (right axis) and the resulting strain response \(\delta\gamma_{xz}\) (left axis) as functions of time. Far from the instability (\(\Delta\sigma/p=10^{-3}\)), the strain amplitude \(\hat{\gamma}\) is small, and the strain oscillates nearly in phase with the applied stress. Near the instability (\(\Delta\sigma/p=10^{-5}\)), however, the strain amplitude increases markedly, accompanied by a larger phase lag \(\delta\) relative to the applied stress. Both the strain amplitude and the phase lag decrease upon rearrest following the mechanical instability. These results demonstrate that the approach to a mechanical instability is accompanied by pronounced changes in macroscopic viscoelasticity.

\noindent\textit{Linear viscoelastic response}.\textemdash{}To quantify the increase in strain amplitude and phase lag near the instability, we examine the frequency dependence of the complex compliance. Following previous formulations of linear viscoelasticity in particulate systems~\cite{Tighe2011,Baumgarten2017,Mizuno2025}, we introduce a generalized displacement vector \(\boldsymbol{q}\) comprising the nonaffine particle displacements and the infinitesimal strains of the periodic cell. The linearized equations of motion are
\begin{equation}
    \boldsymbol{M}\ddot{\boldsymbol{q}}
    +\boldsymbol{D}\dot{\boldsymbol{q}}
    +\boldsymbol{K}\boldsymbol{q}
    =V\delta\sigma_{xz}(t)\boldsymbol{e}_{xz},
    \label{eq:linearized-dynamics}
\end{equation}
where \(\boldsymbol{M}\), \(\boldsymbol{D}\), and \(\boldsymbol{K}\) are the mass, damping, and stiffness matrices, respectively, \(V\) is the system volume, and \(\boldsymbol{e}_{xz}\) is the unit vector corresponding to the \(xz\) shear strain. Solving Eq.~\eqref{eq:linearized-dynamics} in the frequency domain with the convention \(e^{i\omega t}\), we obtain the complex compliance
\begin{equation}
    J^*(\omega)=V\boldsymbol{e}_{xz}^{\mathrm T}
    \left(\boldsymbol{K}+i\omega\boldsymbol{D}-\omega^2\boldsymbol{M}\right)^{-1}
    \boldsymbol{e}_{xz}.
    \label{eq:dynamic-compliance}
\end{equation}
Rewriting Eq.~\eqref{eq:linearized-dynamics} as a system of first-order differential equations and diagonalizing the resulting time-evolution matrix, we obtain
\begin{equation}
 J^*(\omega)=\sum_n\frac{R_n}{i\omega-s_n},
 \label{eq:full-poles}
\end{equation}
where \(R_n\) measures how strongly mode \(n\) couples to the applied shear stress and the resulting shear strain. Details of the derivation are given in Secs.~S2 and S3 of the SM.

Figure~\ref{fig:compliance} shows the storage compliance \(J'\), loss compliance \(J''\), and loss tangent \(\tan\delta=J''/J'\) as functions of angular frequency for different stress differences \(\Delta\sigma\) from the instability. For sufficiently small stress amplitudes \(\hat{\sigma}\), the results of the modal analysis (solid lines) agree well with those of direct simulations under oscillatory shear stress (symbols). As the system approaches the instability, \(J'\) increases markedly at low frequencies [Fig.~\ref{fig:compliance}(a)], while the peak in \(J''\) grows and shifts to lower frequencies [Fig.~\ref{fig:compliance}(b)]. The low-frequency loss tangent also increases [Fig.~\ref{fig:compliance}(c)], indicating a larger phase lag of the strain relative to the applied stress. Similar behavior in \(J'\) and \(J''\) is observed for both small and large strain jumps along the loading path shown in the inset of Fig.~\ref{fig:protocol}(c) [Fig.~\ref{fig:events}]. The corresponding frequency dependence of the complex shear modulus is shown in Fig.~\ref{fig:moduli}.

\noindent\textit{Single-mode origin of viscoelasticity}.\textemdash{}Near a mechanical instability, a single soft mode can dominate nonaffine displacements under quasistatic shear~\cite{Maloney2004,Maloney2006}. Can a single mode also account for the macroscopic response to oscillatory stress? Of the 1534 modes in Eq.~\eqref{eq:full-poles}, we focus on the one whose relaxation rate approaches zero. Its contribution to the complex compliance is
\begin{equation}
    J_1^*(\omega)=\frac{R_1}{i\omega-s_1}.
    \label{eq:coupled-single}
\end{equation}
Both \(s_1\) and \(R_1\) are obtained from the same eigenvalue decomposition used to calculate the full response, with no adjustable parameters. The black dashed lines in Fig.~\ref{fig:compliance} show the single-mode response at \(\Delta\sigma/p=10^{-11}\). Sufficiently close to the instability, this single mode reproduces the frequency dependence of \(J'\), \(J''\), and \(\tan\delta\) at low frequencies. For all 13 instability events, the single-mode approximation accurately reproduces the height and frequency of the low-frequency loss peak [Fig.~\ref{fig:events}].

\endgroup
\begin{figure}[h]
    \centering
    \includegraphics[width=\columnwidth]{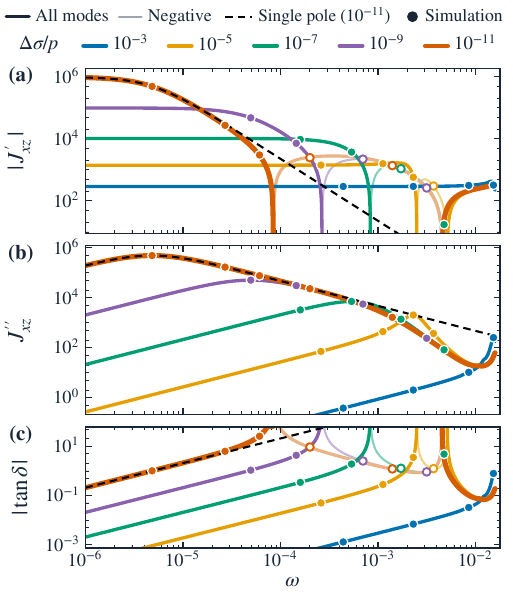}
    \caption{Linear viscoelastic response near a mechanical instability. Solid lines show the response calculated from all modes, with thin, lighter lines indicating the absolute values of negative quantities. Colors represent the normalized stress difference \(\Delta\sigma/p\) from the instability. (a) Storage compliance \(J'_{xz}\), which increases at low frequencies as the instability is approached. (b) Loss compliance \(J''_{xz}\), which increases at low frequencies and exhibits a peak that shifts to lower frequencies. (c) Loss tangent \(\tan\delta=J''_{xz}/J'_{xz}\), whose increase at low frequencies reflects a larger phase lag of the strain relative to the applied stress. The black dashed lines show the contribution of a single relaxation mode at \(\Delta\sigma/p=10^{-11}\), which captures the low-frequency behavior of all three quantities. Symbols represent direct simulations under small oscillatory shear stresses and agree well with the modal analysis.}
    \label{fig:compliance}
\end{figure}

\noindent\textit{Critical scaling}.\textemdash{}We now examine the critical behavior of the viscoelastic response near a mechanical instability within the single-mode approximation. Sufficiently close to the instability, \(s_1\) is real and approaches zero from below, while \(R_1\) approaches a finite positive value (SM, Sec.~S4). Defining the relaxation time as \(\tau=-1/s_1\), we obtain the complex compliance in the low-frequency regime \(\omega\tau\lesssim1\) from Eq.~\eqref{eq:coupled-single} as
\begin{equation}
    J^*(\omega)\simeq\frac{R_1\tau}{1+i\omega\tau}.
    \label{eq:voigt}
\end{equation}
This expression is equivalent to that of a Voigt model with a single relaxation time. Equation~\eqref{eq:voigt} gives the static compliance \(J'(0)\simeq R_1\tau\), the loss peak height \(J''_{\max}\simeq R_1\tau/2\), and the peak frequency \(\omega_{\mathrm{peak}}\simeq1/\tau\). Since \(-s_1\propto(\Delta\sigma)^{1/2}\) [inset of Fig.~\ref{fig:protocol}(d)], the relaxation time diverges as \(\tau\propto(\Delta\sigma)^{-1/2}\). We therefore predict that both the static compliance and the loss peak height diverge as \((\Delta\sigma)^{-1/2}\), while the peak frequency approaches zero as \((\Delta\sigma)^{1/2}\).
\begin{figure}[ht]
    \centering
    \includegraphics[width=\columnwidth]{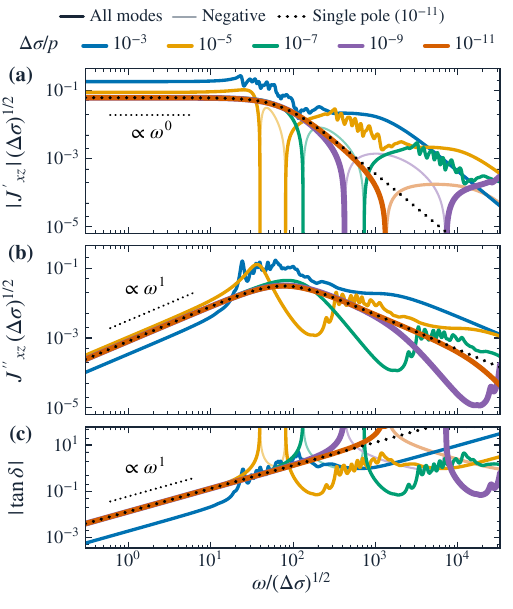}
    \caption{Critical scaling of the linear viscoelastic response near a mechanical instability. Colors represent the normalized stress difference \(\Delta\sigma/p\) from the instability. Solid lines show the response calculated from all modes, with thin, lighter lines indicating the absolute values of negative quantities. Thick dotted lines show the single-mode approximation at \(\Delta\sigma/p=10^{-11}\). Scaling plots of (a) the storage compliance \(J'_{xz}\), (b) the loss compliance \(J''_{xz}\), and (c) the loss tangent \(\tan\delta\). Dividing the angular frequency by \((\Delta\sigma)^{1/2}\) and multiplying both compliances by \((\Delta\sigma)^{1/2}\) lead to a collapse of the low-frequency data onto a single curve in each panel as the instability is approached. In the low-frequency limit, \(J'_{xz}\) approaches a constant, while \(J''_{xz}\) and \(\tan\delta\) are proportional to \(\omega\). Thin black dotted lines serve as guides to these power laws.}
    \label{fig:scaling}
\end{figure}
\begin{figure*}[t]
    \centering
    \includegraphics[width=\textwidth]{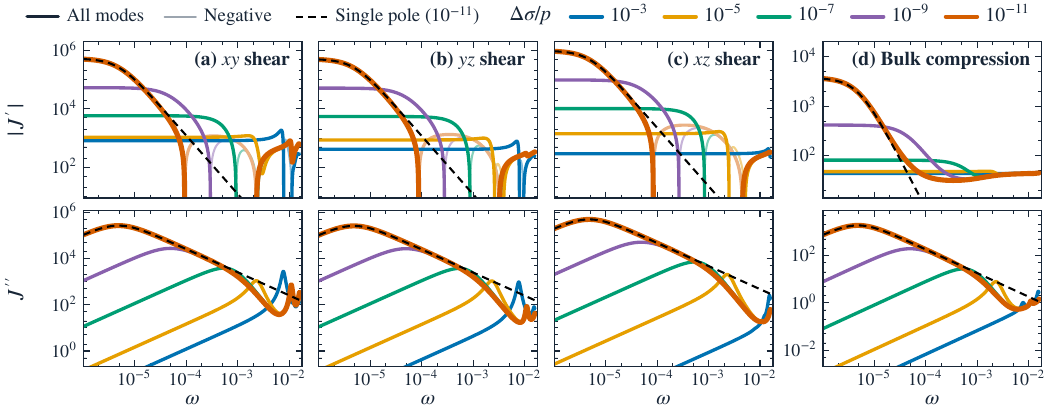}
    \caption{Linear viscoelastic response to different deformations. Colors represent the normalized stress difference \(\Delta\sigma/p\) from the instability. Solid lines show the response calculated from all modes, with thin, lighter lines indicating the absolute values of negative quantities. Black dashed lines show the contribution of a single relaxation mode at \(\Delta\sigma/p=10^{-11}\). Storage compliance \(J'\) (top) and loss compliance \(J''\) (bottom) as functions of angular frequency for (a) \(xy\) shear, (b) \(yz\) shear, (c) \(xz\) shear, and (d) volumetric compression. As the instability is approached, \(J'\) increases at low frequencies, while the peak in \(J''\) grows and shifts to lower frequencies for all four deformations. At \(\Delta\sigma/p=10^{-11}\) (vermilion curves in the bottom row), the low-frequency peaks in \(J''\) occur at the same angular frequency for all four deformations.}
    \label{fig:directions}
\end{figure*}

The complex compliance therefore obeys the scaling form
\begin{equation}
    J^*(\omega,\Delta\sigma)
    \simeq (\Delta\sigma)^{-1/2}
    \mathcal{F}\left[\frac{\omega}{(\Delta\sigma)^{1/2}}\right].
    \label{eq:critical-scaling}
\end{equation}
Figure~\ref{fig:scaling} shows the viscoelastic response rescaled according to this prediction. As the instability is approached, the rescaled \(J'\) and \(J''\) each collapse onto a single curve at low frequencies [Figs.~\ref{fig:scaling}(a) and \ref{fig:scaling}(b)]. The loss tangent \(\tan\delta=J''/J'\) likewise collapses onto a single curve upon rescaling the angular frequency alone [Fig.~\ref{fig:scaling}(c)]. In the low-frequency limit, \(J'\) approaches a constant, while both \(J''\) and \(\tan\delta\) scale linearly with \(\omega\). These results agree with the predictions of the single-mode theory.

\noindent\textit{Viscoelastic response to different deformations}.\textemdash{}Does the critical viscoelastic response also arise for deformations other than shear in the loading direction? Figure~\ref{fig:directions} shows the frequency dependence of the complex compliance for \(xy\), \(yz\), and \(xz\) shear and volumetric compression. As the instability is approached, \(J'\) increases at low frequencies, and the peak in \(J''\) grows and shifts to lower frequencies for all four deformations. Remarkably, near the instability, the peak frequency is the same for all four deformations, although the peak height varies. This common peak frequency follows naturally from the single-mode approximation [Eq.~\eqref{eq:coupled-single}]. The type of deformation affects only the coupling coefficient \(R_1\), which determines the peak height, whereas the peak frequency \(\omega_{\mathrm{peak}}\simeq -s_1\) is set by the relaxation rate of the soft mode (SM, Sec.~S5). Indeed, a single soft mode (black dashed lines) accounts for the low-frequency response to all four deformations.

\noindent\textit{Generality}.\textemdash{}How general is the critical viscoelastic response governed by a single soft mode? To examine the effects of dissipation, we replace contact damping with a drag force proportional to each particle's velocity relative to the background flow and include the fluid's shear and bulk viscosities (Fig.~\ref{fig:fluid}(a)). To examine the effects of interparticle interactions, we consider a binary Lennard-Jones system with attractive interactions (Fig.~\ref{fig:fluid}(b)). In both systems, the low-frequency compliance increases and the loss peak shifts to lower frequencies as the instability is approached. These features are again captured by a single soft mode. The softening of a single mode at a saddle-node bifurcation has been reported in amorphous solids with a wide range of interaction potentials~\cite{Maloney2006,Dasgupta2012,Xu2017}. We therefore expect such critical viscoelastic behavior to be common to amorphous solids that lose mechanical stability through a saddle-node bifurcation.

\noindent\textit{Conclusion}.\textemdash{}We have shown that macroscopic viscoelasticity exhibits critical behavior at low frequencies near a mechanical instability in amorphous solids. This critical behavior originates from the softening of just one of the many modes of the system. As its relaxation rate vanishes, the solid softens and the relaxation time diverges. Based on this microscopic mechanism, we have derived the critical scaling of the complex compliance. The same soft mode governs the critical response to shear in the loading direction as well as to shear in other directions and volumetric compression. Our findings suggest that macroscopic viscoelastic measurements can reveal the softening of a microscopic mode and thereby signal the approach to mechanical instability, even without detailed knowledge of individual particle motions or interactions.

\section*{AI Use Disclosure}
The authors used OpenAI's ChatGPT and Codex to assist with computational work, theoretical analysis, and manuscript preparation. The authors directed the research and take full responsibility for the results and conclusions.

\bibliography{main}

\clearpage
\section*{End Matter}
\setcounter{equation}{0}
\renewcommand{\theequation}{A\arabic{equation}}
\noindent\textit{Model and simulation protocol}.\textemdash{}We consider a three-dimensional amorphous solid composed of \(N=256\) frictionless spheres under periodic boundary conditions. The particle diameters \(d_i\) are uniformly distributed over \([d,1.4d]\), and the particle masses are given by \(m_i=m(d_i/d)^3\), where \(m\) is the mass of a particle of diameter \(d\). We denote the center-to-center distance between particles \(i\) and \(j\) by \(r_{ij}\) and their overlap by \(h_{ij}=(d_i+d_j)/2-r_{ij}\). For particles in contact (\(h_{ij}>0\)), the normal force is
\begin{equation}
    f_{ij}=k_{ij}h_{ij}^{3/2}-\eta_{ij}v_{ij}^{n},
    \label{eq:contact-force}
\end{equation}
where \(v_{ij}^{n}=\dot r_{ij}\) is the relative normal velocity. The elastic and viscous coefficients are given by
\begin{equation}
    k_{ij}=\frac{k}{d}\sqrt{\frac{d_i d_j}{2(d_i+d_j)}},\qquad
    \eta_{ij}=\alpha\sqrt{m_{ij}k_{ij}h_{ij}^{1/2}},
    \label{eq:contact-coefficients}
\end{equation}
where \(k\) sets the scale of the contact stiffness and \(m_{ij}=m_i m_j/(m_i+m_j)\) is the reduced mass. We adopt the damping model of Tsuji et al.~\cite{Tsuji1992} and set the dimensionless damping coefficient to \(\alpha=0.48188\), corresponding to a coefficient of restitution of \(e=0.5\)~\cite{Marshall2009}. Throughout this work, we express length, mass, time, and stress in units of \(d\), \(m\), \(\sqrt{m/k}\), and \(k/d\), respectively.

We apply shear under stress control [Fig.~\ref{fig:protocol}(a)]. The periodic cell is allowed to undergo three shear deformations and an isotropic volume change. We control the static shear stress \(\sigma\) in the \(xz\) direction while maintaining a constant mean pressure \(p=-\mathrm{tr}\,\boldsymbol{\sigma}/3=4\times10^{-4}\) and zero shear stresses \(\sigma_{xy}=\sigma_{yz}=0\) (SM, Sec.~S1). We first relax a random configuration at an initial packing fraction of \(0.66\) using the FIRE algorithm~\cite{Bitzek2006}. We then increase the stress ratio \(\sigma/p\), typically in increments of \(10^{-3}\), and obtain a force-balanced state at each step. Near an irreversible particle rearrangement, we progressively reduce the stress increment and track the force-balanced states to determine the critical stress \(\sigma_c\) at which mechanical stability is lost (SM, Sec.~S4). In the main text, we focus on the mechanical instability shown in Fig.~\ref{fig:protocol} (\(\sigma_c/p\simeq0.1284412\)) and define the distance to the instability as \(\Delta\sigma=\sigma_c-\sigma\).

For the mode analysis, we iteratively remove particles with fewer than four contacts to exclude rattlers, i.e., particles that do not belong to the force-bearing contact network. For Fig.~\ref{fig:protocol}(d), we further remove the degrees of freedom associated with uniform translations and denote the eigenvalues of the time-evolution matrix for the coupled particle and cell dynamics by \(s_1,s_2,\ldots\), in order of increasing relaxation rate \(-\mathrm{Re}\,s_n\) (SM, Secs.~S2 and S3).

\noindent\textit{Linear viscoelastic response}.\textemdash{}We use two methods to determine the complex compliance: direct simulations under oscillatory shear stress and modal decomposition of the linearized equations of motion. We perform direct simulations for selected stress levels and frequencies to validate the modal analysis.

In the first method, we superimpose a small oscillatory shear stress on the static shear stress \(\sigma\) according to Eq.~\eqref{eq:oscillatory-stress} [Fig.~\ref{fig:protocol}(b)]. We integrate the equations of motion in time, accounting for particle inertia, and determine the deformation rates of the periodic cell at each time step to satisfy the prescribed stress conditions (SM, Sec.~S1). We choose the amplitude \(\hat{\sigma}\) sufficiently small to prevent changes in the contact network during oscillation. For Fig.~\ref{fig:protocol}(e), we set \(\hat{\sigma}/p=2\times10^{-7}\). For Fig.~\ref{fig:compliance}, we set \(\hat{\sigma}/\Delta\sigma=0.002\) for \(\Delta\sigma/p=10^{-3}\) and \(0.02\) otherwise. We increase the amplitude smoothly over the first four cycles. Once the transient response has decayed, we calculate the complex compliance from the stress and strain components at the driving frequency over the last four cycles using Eq.~\eqref{eq:complex-compliance}.

In the second method, we rewrite Eq.~\eqref{eq:linearized-dynamics} in first-order form and perform a modal decomposition~\cite{Tisseur2001}. The state variables comprise the nonaffine particle displacements and their time derivatives, with uniform translations removed, together with the three shear strains and the volumetric compressive strain of the periodic cell. We neglect cell inertia and determine the strain rates from the four stress-control conditions (SM, Sec.~S2). We diagonalize the time-evolution matrix to obtain the eigenvalue \(s_n\) and coupling coefficient \(R_n\) of each mode. Summing the contributions of all modes according to Eq.~\eqref{eq:full-poles} yields the complex compliance (SM, Sec.~S3). The configurations analyzed in Figs.~\ref{fig:compliance}--\ref{fig:directions} contain no rattlers and thus have \(2(3N-3)+4=1534\) modes. In the single-mode approximation, we retain only the slowest mode in the regime where \(s_1\) is real and negative (SM, Sec.~S4).

\setcounter{figure}{0}
\renewcommand{\thefigure}{A\arabic{figure}}
\begingroup
\setlength{\intextsep}{5pt plus 1pt minus 1pt}
\setlength{\abovecaptionskip}{4pt}
\noindent\textit{Comparison across instability events}.\textemdash{}We examine the response to \(xz\) shear for all 13 instability events along the loading path shown in the inset of Fig.~\ref{fig:protocol}(c) (Fig.~\ref{fig:events}). Sufficiently close to each instability, the low-frequency storage compliance \(J'\) increases and the low-frequency peak in the loss compliance \(J''\) grows and shifts to lower frequencies. A single soft mode accurately reproduces both the height and frequency of this peak.

\begin{figure}[htbp]
    \centering
    \includegraphics[width=\columnwidth]{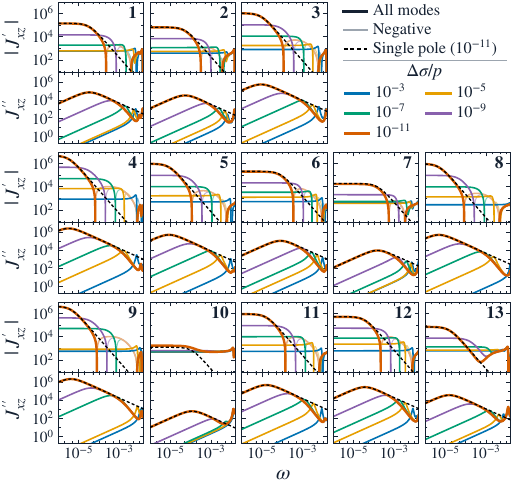}
    \caption{Storage (top) and loss (bottom) compliances for \(xz\) shear at all 13 instability events, arranged in the order of loading. The number in the upper right corner of each pair indicates the event number. Colors represent the normalized stress difference \(\Delta\sigma/p\) from each instability. Solid lines show the full modal response, and dashed lines show the single-mode approximation at \(\Delta\sigma/p=10^{-11}\). Lighter lines indicate the absolute values of negative quantities. Event 8 corresponds to Fig.~\ref{fig:compliance}.}
    \label{fig:events}
\end{figure}

\noindent\textit{Complex shear modulus}.\textemdash{}Figure~\ref{fig:moduli} shows the complex shear modulus \(G_{xz}^*=1/J_{xz}^*\) calculated from the complex compliance in Fig.~\ref{fig:compliance}. As the instability is approached, the low-frequency storage modulus \(G'_{xz}\) decreases, whereas the strain amplitude per unit stress \(\lvert J_{xz}^*\rvert\) increases. This amplification of the strain response may make the critical behavior easier to observe experimentally through compliance measurements than through modulus measurements.

\begin{figure}[htbp]
    \centering
    \includegraphics[width=\columnwidth]{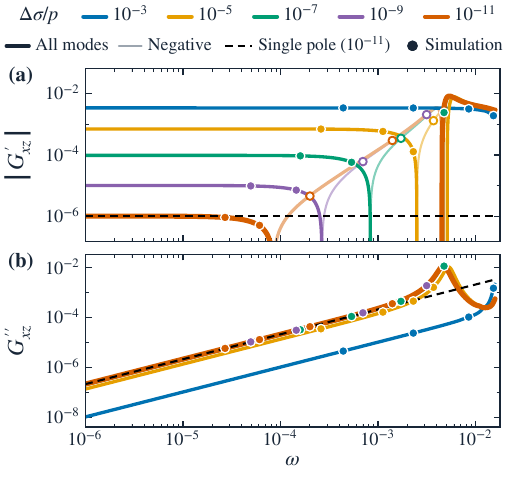}
    \caption{Complex shear modulus near a mechanical instability. Colors represent the normalized stress difference \(\Delta\sigma/p\) from the instability. Solid lines show the response calculated from all modes, with thin, lighter lines indicating the absolute values of negative quantities. (a) Storage modulus \(G'_{xz}\), which decreases markedly at low frequencies as the instability is approached. (b) Loss modulus \(G''_{xz}\), which is proportional to the angular frequency \(\omega\) at low frequencies and becomes weakly dependent on \(\Delta\sigma/p\) near the instability. Dashed lines show the reciprocal of the single-mode compliance, \(1/J_1^*\), at \(\Delta\sigma/p=10^{-11}\). Symbols represent direct simulations under small-amplitude oscillatory shear stress and agree well with the full modal response.}
    \label{fig:moduli}
\end{figure}

\noindent\textit{Effect of damping}.\textemdash{}To examine the effect of the dissipation mechanism, we use the same particle configurations as in Fig.~\ref{fig:compliance} and replace contact damping with viscous dissipation in a background fluid~\cite{Baumgarten2017}. The fluid deforms affinely with the periodic cell. Each particle experiences a drag force proportional to its velocity relative to the background flow. After removing uniform translation, the drag force is \(\boldsymbol F_i^{\mathrm{drag}}=-\zeta(\boldsymbol v_i-\overline{\boldsymbol v})\), where \(\boldsymbol v_i=\dot{\boldsymbol r}_i-\boldsymbol\kappa\boldsymbol r_i\) is the nonaffine velocity (SM, Sec.~S1), \(\overline{\boldsymbol v}\) is its average over all particles, and \(\zeta\) is the drag coefficient.

The fluid itself also dissipates energy through shear and volumetric deformation. Its contributions to the shear stresses and mean pressure are \(\eta_f\kappa_{\alpha\beta}\) (\(\alpha\beta=xy,xz,yz\)) and \(-\eta_b\dot V/V\), respectively. We set the shear and bulk viscosities equal, \(\eta_f=\eta_b=\zeta/(3\pi d_{\mathrm{ref}})\), where \(d_{\mathrm{ref}}\) is a reference particle diameter. For the Hertzian system, we use \(d_{\mathrm{ref}}=d\) and \(\zeta=0.09605\).

All four cell strains remain dynamical variables, so Eq.~\eqref{eq:full-poles} again includes \(2(3N-3)+4\) modes. Changing the damping shifts the loss peak frequency, but a single soft mode still dominates the low-frequency response near the instability [Fig.~\ref{fig:fluid}(a)].

\noindent\textit{Effect of the interaction potential}.\textemdash{}We use an 80:20 Kob--Andersen mixture~\cite{Kob1995} (\(N=200\), \(m_A=m_B=1\)) with Lennard-Jones parameters \((\sigma_{AA},\sigma_{AB},\sigma_{BB})=(1,0.80,0.88)\) and \((\epsilon_{AA},\epsilon_{AB},\epsilon_{BB})=(1,1.5,0.5)\). We smooth each potential so that it and its first two derivatives vanish at \(2.5\sigma_{\alpha\beta}\). With the same damping law (\(d_{\mathrm{ref}}=\sigma_{AA}\), \(\zeta=1\)) and fixed \(p=1.1497\), one soft mode dominates the low-frequency response near the first \(xz\) shear instability [Fig.~\ref{fig:fluid}(b)].

\begin{figure}[!htbp]
    \centering
    \includegraphics[width=0.73\columnwidth]{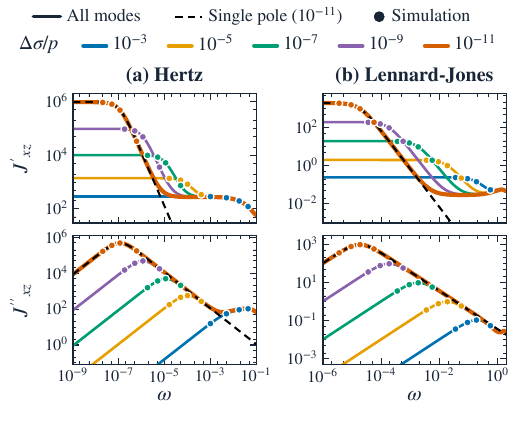}
    \caption{Effect of the dissipation mechanism on the linear viscoelastic response. Storage (top) and loss (bottom) compliances of (a) Hertzian spheres and (b) a binary Lennard-Jones mixture. In both systems, we replace damping due to the relative velocities of contacting particles with background drag and viscous stresses arising from the shear and bulk viscosities of the fluid. Colors indicate \(\Delta\sigma/p\). Solid lines show the full modal response, and circles show direct simulations. As \(\Delta\sigma\) decreases, low-frequency \(J'_{xz}\) increases, and the \(J''_{xz}\) peak grows and shifts to lower frequencies. At \(\Delta\sigma/p=10^{-11}\), a single soft mode (black dashed lines) captures both low-frequency responses.}
    \label{fig:fluid}
\end{figure}

\endgroup

    \clearpage
    \let\finishsupplement\relax
    \newcommand{\protocolfig}{\ref{fig:protocol}}
    \newcommand{\compliancefig}{\ref{fig:compliance}}
    \newcommand{\scalingfig}{\ref{fig:scaling}}
    \newcommand{\directionsfig}{\ref{fig:directions}}
    \newcommand{\fluidfig}{\ref{fig:fluid}}
\onecolumngrid
\setcounter{page}{1}
\renewcommand{\thepage}{S\arabic{page}}
\setcounter{equation}{0}
\renewcommand{\theequation}{S\arabic{equation}}

\section*{Supplemental Material}
\setlength{\abovedisplayskip}{7pt plus 2pt minus 2pt}
\setlength{\belowdisplayskip}{7pt plus 2pt minus 2pt}
\setlength{\parskip}{2pt plus 1pt}
\newcommand{\shead}[1]{\par\medskip\noindent\textbf{#1}\par\nobreak}
\shead{S1. Equations of motion under stress control}
In this section, we derive the equations of motion for the particles and the periodic cell under stress control. We consider a three-dimensional system of \(N\) frictionless spheres under periodic boundary conditions. We account for particle inertia and treat the periodic cell as massless, so that the internal stress balances the applied stress at each instant. We first describe particle motion in a deforming cell and then derive the cell deformation rates from the stress balance.

\shead{A. Motion of the periodic cell and particles}
We describe the periodic cell by a matrix \(\boldsymbol H\) whose columns are the three cell edge vectors. The cell volume is \(V=\det\boldsymbol H\). We allow shear in the \(xy\), \(xz\), and \(yz\) directions and isotropic volume changes. The time evolution of the cell is described by the velocity gradient tensor \(\boldsymbol\kappa\) as
\begin{equation}
 \dot{\boldsymbol H}=\boldsymbol \kappa\boldsymbol H,\qquad
 \boldsymbol \kappa=
 \begin{pmatrix}
 \dot V/(3V)&\kappa_{xy}&\kappa_{xz}\\
 0&\dot V/(3V)&\kappa_{yz}\\
 0&0&\dot V/(3V)
 \end{pmatrix}.
 \label{eq:s-cell}
\end{equation}
Here, \(\kappa_{xy}\), \(\kappa_{xz}\), and \(\kappa_{yz}\) are the shear rates in the respective directions. The diagonal components are all equal to \(\dot V/(3V)\) because the cell expands or contracts isotropically.

The velocity of each particle can be decomposed into the affine velocity associated with the cell deformation and the nonaffine velocity relative to this motion. Denoting the position, nonaffine velocity, and mass of particle \(i\) by \(\boldsymbol r_i\), \(\boldsymbol v_i\), and \(m_i\), respectively, we write the SLLOD equations of motion as~\cite{Daivis2006,Hayakawa2010}
\begin{equation}
 \dot{\boldsymbol r}_i=\boldsymbol \kappa\boldsymbol r_i+\boldsymbol v_i,\qquad m_i\dot{\boldsymbol v}_i=\sum_{j\ne i}\boldsymbol f_{ij}-m_i\boldsymbol \kappa\boldsymbol v_i .
 \label{eq:s-particle}
\end{equation}
Here, \(\boldsymbol f_{ij}\) is the force exerted by particle \(j\) on particle \(i\). An isotropic volume change, for example, contributes \((\dot V/3V)\boldsymbol r_i\) to the affine velocity in the first equation and \(-(\dot V/3V)\boldsymbol v_i\) to the time derivative of the nonaffine velocity in the second.

To integrate Eqs.~\eqref{eq:s-cell} and \eqref{eq:s-particle} in time, we must determine both the interparticle forces \(\boldsymbol f_{ij}\) and the velocity gradient tensor \(\boldsymbol\kappa\) at each time step.

\shead{B. Interparticle forces and cell deformation rates}
Particles in contact interact through a Hertzian elastic force and a viscous force proportional to their relative velocity along the contact normal. Let \(\boldsymbol r_{ij}\) be the separation vector from particle \(j\) to particle \(i\), accounting for periodic boundary conditions. The interparticle distance and the unit normal vector are \(r_{ij}=|\boldsymbol r_{ij}|\) and \(\boldsymbol n_{ij}=\boldsymbol r_{ij}/r_{ij}\), respectively. Denoting the diameter of particle \(i\) by \(d_i\) and the overlap by \(h_{ij}=(d_i+d_j)/2-r_{ij}\), we write the interparticle force as
\begin{equation}
 \boldsymbol f_{ij}=
 \begin{cases}
 (k_{ij}h_{ij}^{3/2}-\eta_{ij}\dot r_{ij})\boldsymbol n_{ij},&h_{ij}>0,\\
 \boldsymbol 0,&h_{ij}\leq0,
 \end{cases}
 \label{eq:s-contact}
\end{equation}
where \(k_{ij}\) and \(\eta_{ij}\) are the elastic and damping coefficients, respectively.

Both the nonaffine motion of the particles and the deformation of the cell contribute to the rate of change of the interparticle distance. From Eq.~\eqref{eq:s-particle}, we obtain
\begin{equation}
 \dot r_{ij}=\boldsymbol n_{ij}\cdot\dot{\boldsymbol r}_{ij}=\boldsymbol n_{ij}\cdot(\boldsymbol v_i-\boldsymbol v_j)+\boldsymbol n_{ij}\cdot\boldsymbol \kappa\boldsymbol r_{ij}.
 \label{eq:s-distance}
\end{equation}
Substituting Eq.~\eqref{eq:s-cell} into the second term on the right-hand side gives
\begin{equation}
 \boldsymbol n_{ij}\cdot\boldsymbol \kappa\boldsymbol r_{ij}
 =n_{ij,x}r_{ij,y}\kappa_{xy}+n_{ij,x}r_{ij,z}\kappa_{xz}+n_{ij,y}r_{ij,z}\kappa_{yz}+\frac{r_{ij}}{3}\frac{\dot V}{V},
 \label{eq:s-affine-rate}
\end{equation}
where we have used \(\boldsymbol n_{ij}\cdot\boldsymbol r_{ij}=r_{ij}\) in the last term. Thus, even when the particles move affinely with the cell, a viscous force arises whenever the cell deformation changes the interparticle distance.

To express Eq.~\eqref{eq:s-affine-rate} in a compact form, we collect the four cell deformation rates and their respective coefficients into two vectors,
\begin{equation}
 \boldsymbol w=\begin{pmatrix}\kappa_{xy}\\\kappa_{xz}\\\kappa_{yz}\\-\dot V/V\end{pmatrix},
 \qquad
 \boldsymbol g_{ij}=\begin{pmatrix}n_{ij,x}r_{ij,y}\\n_{ij,x}r_{ij,z}\\n_{ij,y}r_{ij,z}\\-r_{ij}/3\end{pmatrix}.
 \label{eq:s-geometry}
\end{equation}
We take compression to be positive. The fourth component of \(\boldsymbol w\) is therefore \(-\dot V/V\), with coefficient \(-r_{ij}/3\) in Eq.~\eqref{eq:s-affine-rate}. Equation~\eqref{eq:s-distance} then becomes
\begin{equation}
 \dot r_{ij}=\boldsymbol n_{ij}\cdot(\boldsymbol v_i-\boldsymbol v_j)+\boldsymbol g_{ij}^{\mathrm T}\boldsymbol w.
 \label{eq:s-rate}
\end{equation}
Substituting Eq.~\eqref{eq:s-rate} into Eq.~\eqref{eq:s-contact}, we obtain the force between particles in contact,
\begin{equation}
 \boldsymbol f_{ij}=\left(f_{ij}^{(0)}-\eta_{ij}\boldsymbol g_{ij}^{\mathrm T}\boldsymbol w\right)\boldsymbol n_{ij},
 \label{eq:s-force}
\end{equation}
where
\begin{equation}
 f_{ij}^{(0)}=k_{ij}h_{ij}^{3/2}-\eta_{ij}\boldsymbol n_{ij}\cdot(\boldsymbol v_i-\boldsymbol v_j).
 \label{eq:s-base-force}
\end{equation}
Here, \(f_{ij}^{(0)}\) is the part of the normal force that is independent of the cell deformation rates. At each time step, \(f_{ij}^{(0)}\), \(\eta_{ij}\), and \(\boldsymbol g_{ij}\) can be calculated from the particle configuration and nonaffine velocities. The interparticle forces thus depend linearly on the four unknown cell deformation rates \(\boldsymbol w\).

\shead{C. Determining the cell deformation rates from stress balance}
We determine the cell deformation rates by requiring the internal stress to match the prescribed external stress. Taking tensile stress to be positive, we write the internal stress tensor as
\begin{equation}
 \boldsymbol \sigma=-\frac{1}{V}\left(\sum_{i<j}\boldsymbol f_{ij}\boldsymbol r_{ij}^{\mathrm T}
 +\sum_i m_i\boldsymbol v_i\boldsymbol v_i^{\mathrm T}\right).
 \label{eq:s-stress}
\end{equation}
The first and second terms represent the contributions from interparticle forces and particle motion, respectively.

We maintain a constant mean pressure \(p=-\mathrm{tr}\,\boldsymbol \sigma/3\) and keep the \(xy\) and \(yz\) shear stresses at zero. In the \(xz\) direction, we superimpose a small oscillatory stress \(\delta\sigma_{xz}(t)\) on the static shear stress \(\sigma\). The four stress conditions at each time step are therefore
\begin{equation}
 \begin{pmatrix}\sigma_{xy}\\\sigma_{xz}\\\sigma_{yz}\\-\mathrm{tr}\,\boldsymbol \sigma/3\end{pmatrix}
 =\begin{pmatrix}0\\\sigma+\delta\sigma_{xz}(t)\\0\\p\end{pmatrix}.
 \label{eq:s-control}
\end{equation}

To see how these conditions determine the cell deformation rates, consider the \(xz\) component of Eq.~\eqref{eq:s-stress},
\[
 V\sigma_{xz}=-\sum_{i<j}f_{ij,x}r_{ij,z}-\sum_i m_iv_{i,x}v_{i,z}.
\]
Substituting the interparticle force from Eq.~\eqref{eq:s-force} gives
\begin{equation}
 \begin{aligned} V\sigma_{xz}
 &={}-\sum_{i<j}f_{ij}^{(0)}n_{ij,x}r_{ij,z}
 -\sum_i m_iv_{i,x}v_{i,z}\\ &+\sum_{i<j}\eta_{ij}n_{ij,x}r_{ij,z}\boldsymbol g_{ij}^{\mathrm T}\boldsymbol w. \end{aligned}
 \label{eq:s-xz}
\end{equation}
The first two terms on the right-hand side are known from the particle configuration and nonaffine velocities. Only the third term depends on the unknown cell deformation rates \(\boldsymbol w\). The factor \(n_{ij,x}r_{ij,z}\) is the second component of \(\boldsymbol g_{ij}\) defined in Eq.~\eqref{eq:s-geometry}. Similarly, the expressions for \(\sigma_{xy}\), \(\sigma_{yz}\), and \(p=-\mathrm{tr}\,\boldsymbol \sigma/3\) involve the first, third, and fourth components of \(\boldsymbol g_{ij}\), respectively.

Combining the four stress conditions and collecting the terms proportional to \(\boldsymbol w\) on the left-hand side yields a system of four linear equations,
\begin{equation}
 \boxed{\boldsymbol D_{\epsilon\epsilon}\boldsymbol w=\boldsymbol b}.
 \label{eq:s-cell-solve}
\end{equation}
Here, \(\boldsymbol D_{\epsilon\epsilon}\) is the \(4\times4\) damping matrix associated with cell deformation,
\begin{equation}
 \begin{aligned} \boldsymbol D_{\epsilon\epsilon}&=\sum_{i<j}\eta_{ij}\boldsymbol g_{ij}\boldsymbol g_{ij}^{\mathrm T}\\
 &=\sum_{i<j}\eta_{ij}
 \begin{pmatrix}
 g_1^2&g_1g_2&g_1g_3&g_1g_4\\
 g_2g_1&g_2^2&g_2g_3&g_2g_4\\
 g_3g_1&g_3g_2&g_3^2&g_3g_4\\
 g_4g_1&g_4g_2&g_4g_3&g_4^2
 \end{pmatrix}, \end{aligned}
 \label{eq:s-cell-viscosity}
\end{equation}
where \(g_a\) denotes the \(a\)th component of \(\boldsymbol g_{ij}\) for brevity. The vector \(\boldsymbol b\) contains the prescribed external stress and the contributions to the internal stress that are independent of the cell deformation rates,
\begin{equation}
 \boldsymbol b=V\begin{pmatrix}0\\\sigma+\delta\sigma_{xz}(t)\\0\\p\end{pmatrix}
 +\sum_{i<j}f_{ij}^{(0)}\boldsymbol g_{ij}
 +\sum_i m_i\begin{pmatrix}v_{i,x}v_{i,y}\\v_{i,x}v_{i,z}\\v_{i,y}v_{i,z}\\-|\boldsymbol v_i|^2/3\end{pmatrix}.
 \label{eq:s-cell-rhs}
\end{equation}
The sums over particle pairs in Eqs.~\eqref{eq:s-cell-viscosity} and \eqref{eq:s-cell-rhs} run over all contacting pairs.

Provided that \(\boldsymbol D_{\epsilon\epsilon}\) is nonsingular, the cell deformation rates are uniquely determined by
\begin{equation}
 \boxed{\boldsymbol w=\boldsymbol D_{\epsilon\epsilon}^{-1}\boldsymbol b}.
 \label{eq:s-cell-rate}
\end{equation}
At each time step, we solve Eq.~\eqref{eq:s-cell-solve} to determine the velocity gradient \(\boldsymbol\kappa\). We then integrate Eqs.~\eqref{eq:s-cell} and \eqref{eq:s-particle} to update the periodic cell and the particle positions and velocities under the prescribed stress conditions.

\shead{S2. Linearization of the equations of motion}
\setlength{\abovedisplayskip}{5pt plus 2pt minus 2pt}
\setlength{\belowdisplayskip}{5pt plus 2pt minus 2pt}
To describe the response to a small oscillatory stress, we linearize the particle equations of motion and the stress conditions for the periodic cell about a force-balanced state. We express the resulting equations in terms of the mass, damping, and stiffness matrices.

\shead{A. Force-balanced state and small displacements}
We consider a system in which both the particles and the periodic cell are at rest under a static shear stress \(\sigma\) and a mean pressure \(p\). We denote quantities in this force-balanced state by a superscript \(0\) and deviations from this state by \(\delta\). Thus, for any physical quantity \(X\), we write \(X(t)=X^0+\delta X(t)\). A dot denotes a time derivative.

In the force-balanced state, the nonaffine particle velocities and the velocity gradient of the cell vanish, and the net force on each particle is zero. Hence,
\begin{equation}
 \boldsymbol v_i^0=\boldsymbol 0,\qquad \boldsymbol \kappa^0=\boldsymbol 0,\qquad \sum_{j\ne i}\boldsymbol f_{ij}^0=\boldsymbol 0,
 \label{eq:s-rest}
\end{equation}
where \(\boldsymbol f_{ij}^0\) is the force exerted by particle \(j\) on particle \(i\) in this state. The internal stress also satisfies Eq.~\eqref{eq:s-control} with \(\delta\sigma_{xz}=0\).

We now apply a small oscillatory shear stress \(\delta\sigma_{xz}(t)\) to this state. In linearizing the equations of motion, we make two assumptions.
\begin{enumerate}
 \item No contacts are formed or broken during oscillation.
 \item The particle displacements, cell strains, and their time derivatives are sufficiently small that terms of second and higher orders can be neglected.
\end{enumerate}

We decompose the displacement of each particle into an affine displacement due to the uniform deformation of the cell and a nonaffine displacement relative to this deformation. Let \(\boldsymbol H^0\) and \(\boldsymbol r_i^0\) denote the cell matrix and the position of particle \(i\) in the force-balanced state, respectively. The deformed cell and particle positions are then given by
\begin{equation}
 \boldsymbol H(t)=(\boldsymbol I+\boldsymbol G)\boldsymbol H^0,\qquad \boldsymbol r_i(t)=(\boldsymbol I+\boldsymbol G)\boldsymbol r_i^0+\boldsymbol u_i,
 \label{eq:s-affine}
\end{equation}
where \(\boldsymbol I\) is the \(3\times3\) identity matrix and \(\boldsymbol G\) describes the infinitesimal deformation of the cell. The affine and nonaffine displacements of particle \(i\) are therefore \(\boldsymbol G\boldsymbol r_i^0\) and \(\boldsymbol u_i\), respectively.

For the cell deformation specified in Eq.~\eqref{eq:s-cell}, the matrix \(\boldsymbol G\) takes the form
\begin{equation}
 \boldsymbol G=\begin{pmatrix}
 \delta V/(3V)&\delta\gamma_{xy}&\delta\gamma_{xz}\\
 0&\delta V/(3V)&\delta\gamma_{yz}\\
 0&0&\delta V/(3V)
 \end{pmatrix}.
 \label{eq:s-strain}
\end{equation}
Here, \(V=\det\boldsymbol H^0\) is the cell volume in the force-balanced state, \(\delta V=V(t)-V\) is the change in volume, and \(\delta\gamma_{xy}\), \(\delta\gamma_{xz}\), and \(\delta\gamma_{yz}\) are the infinitesimal shear strains in the respective directions.

To describe the particle and cell displacements together, we collect the nonaffine particle displacements, excluding uniform translations, into a column vector \(\boldsymbol u\) and the four cell strains into a column vector \(\boldsymbol\epsilon\). We then define the generalized displacement vector \(\boldsymbol q\) as
\begin{equation}
 \boldsymbol q=\begin{pmatrix}\boldsymbol u\\\boldsymbol \epsilon\end{pmatrix},\qquad
 \boldsymbol \epsilon=\begin{pmatrix}\delta\gamma_{xy}\\\delta\gamma_{xz}\\\delta\gamma_{yz}\\-\delta V/V\end{pmatrix}.
 \label{eq:s-coordinates}
\end{equation}
The fourth component, \(-\delta V/V\), is the volumetric compressive strain.

For the mode analysis, we iteratively remove particles with fewer than four contacts until no such particles remain. This procedure eliminates trivial zero modes associated with particles outside the force-bearing contact network (rattlers). Hereafter, \(N\) denotes the number of remaining particles. Excluding the three uniform translations leaves \(3N-3\) particle degrees of freedom. Including the four cell degrees of freedom gives \(3N+1\) components of \(\boldsymbol q\). The configurations analyzed in Figs.~\compliancefig--\directionsfig{} of the main text contain no rattlers. Thus, \(N=256\), with 765 particle degrees of freedom and 769 degrees of freedom in total. We next derive the equations of motion for \(\boldsymbol q\).

\shead{B. Linearization of the particle equations of motion}
We first express the nonaffine velocity \(\boldsymbol v_i\) in terms of the nonaffine displacement \(\boldsymbol u_i\). Differentiating the first equation in Eq.~\eqref{eq:s-affine} with respect to time gives
\[
 \dot{\boldsymbol H}=\dot{\boldsymbol G}\boldsymbol H^0.
\]
On the other hand, substituting Eq.~\eqref{eq:s-affine} into Eq.~\eqref{eq:s-cell} gives
\[
 \dot{\boldsymbol H}=\boldsymbol\kappa(\boldsymbol I+\boldsymbol G)\boldsymbol H^0.
\]
Equating these expressions and multiplying both sides by \((\boldsymbol H^0)^{-1}\) from the right, we obtain
\[
 \dot{\boldsymbol G}=\boldsymbol\kappa+\boldsymbol\kappa\boldsymbol G.
\]
Since both the velocity gradient \(\boldsymbol\kappa\) and the deformation \(\boldsymbol G\) are first-order quantities, their product is of second order. Neglecting this term gives
\begin{equation}
 \dot{\boldsymbol G}=\boldsymbol\kappa.
 \label{eq:s-gradient}
\end{equation}
To first order, the cell deformation rates in Eq.~\eqref{eq:s-geometry} are therefore the time derivatives of the strains in Eq.~\eqref{eq:s-coordinates}, \(\boldsymbol w=\dot{\boldsymbol\epsilon}\). In particular, \(\kappa_{\alpha\beta}=\delta\dot{\gamma}_{\alpha\beta}\) for \(\alpha\beta=xy,xz,yz\).

We next differentiate the second equation in Eq.~\eqref{eq:s-affine} with respect to time. Using Eq.~\eqref{eq:s-gradient}, we obtain
\[
 \dot{\boldsymbol r}_i=\dot{\boldsymbol G}\boldsymbol r_i^0+\dot{\boldsymbol u}_i
 =\boldsymbol\kappa\boldsymbol r_i^0+\dot{\boldsymbol u}_i.
\]
Alternatively, substituting Eq.~\eqref{eq:s-affine} into the first equation in Eq.~\eqref{eq:s-particle} gives
\[
 \begin{aligned}
 \dot{\boldsymbol r}_i
 &=\boldsymbol\kappa\left[(\boldsymbol I+\boldsymbol G)\boldsymbol r_i^0+\boldsymbol u_i\right]+\boldsymbol v_i\\
 &=\boldsymbol\kappa\boldsymbol r_i^0+\boldsymbol\kappa\boldsymbol G\boldsymbol r_i^0+\boldsymbol\kappa\boldsymbol u_i+\boldsymbol v_i.
 \end{aligned}
\]
The second and third terms on the right-hand side are of second order because \(\boldsymbol\kappa\), \(\boldsymbol G\), and \(\boldsymbol u_i\) are all first-order quantities. Neglecting these terms and comparing the two expressions for \(\dot{\boldsymbol r}_i\), we obtain
\begin{equation}
 \boldsymbol v_i=\dot{\boldsymbol u}_i.
 \label{eq:s-velocity}
\end{equation}

We now linearize the equation of motion for particle \(i\). Let \(\boldsymbol F_i=\sum_{j\ne i}\boldsymbol f_{ij}\) denote the net interparticle force on particle \(i\). The second equation in Eq.~\eqref{eq:s-particle} reads
\[
 m_i\dot{\boldsymbol v}_i=\boldsymbol F_i-m_i\boldsymbol\kappa\boldsymbol v_i.
\]
Writing \(\boldsymbol F_i=\boldsymbol F_i^0+\delta\boldsymbol F_i\) and using Eq.~\eqref{eq:s-velocity}, we obtain
\[
 m_i\ddot{\boldsymbol u}_i=\boldsymbol F_i^0+\delta\boldsymbol F_i-m_i\boldsymbol\kappa\dot{\boldsymbol u}_i.
\]
The first term vanishes because the forces balance in the reference state [Eq.~\eqref{eq:s-rest}]. The last term is of second order because both \(\boldsymbol\kappa\) and \(\dot{\boldsymbol u}_i\) vanish in the reference state and are first-order quantities under the applied oscillatory stress. Retaining only the first-order terms gives
\begin{equation}
 m_i\ddot{\boldsymbol u}_i=\delta\boldsymbol F_i.
 \label{eq:s-particle-inc}
\end{equation}

To express the force variation in terms of the particle and cell displacements, we collect the particle forces into a column vector \(\boldsymbol F\) using the same coordinates as \(\boldsymbol u\), with uniform translations removed. According to Eqs.~\eqref{eq:s-contact} and \eqref{eq:s-distance}, the interparticle forces depend on the particle positions, the cell shape, and their time derivatives. We can therefore write
\[
 \boldsymbol F=\boldsymbol F(\boldsymbol u,\boldsymbol\epsilon,\dot{\boldsymbol u},\dot{\boldsymbol\epsilon}).
\]
Expanding \(\boldsymbol F\) about the force-balanced state and neglecting terms of second and higher orders gives
\begin{equation}
 \begin{aligned}
 \delta\boldsymbol F
 &={}\left.\frac{\partial\boldsymbol F}{\partial\boldsymbol u}\right|_0\boldsymbol u
 +\left.\frac{\partial\boldsymbol F}{\partial\boldsymbol\epsilon}\right|_0\boldsymbol\epsilon\\
 &\quad+\left.\frac{\partial\boldsymbol F}{\partial\dot{\boldsymbol u}}\right|_0\dot{\boldsymbol u}
 +\left.\frac{\partial\boldsymbol F}{\partial\dot{\boldsymbol\epsilon}}\right|_0\dot{\boldsymbol\epsilon}.
 \end{aligned}
 \label{eq:s-force-taylor}
\end{equation}
Each partial derivative is a Jacobian matrix evaluated at the force-balanced state.

We define the stiffness and damping matrices from the derivatives with respect to the displacements and velocities, respectively,
\begin{equation}
 \begin{aligned}
 \boldsymbol K_{u u}&=-\left.\frac{\partial \boldsymbol F}{\partial \boldsymbol u}\right|_0,&\boldsymbol K_{u \epsilon}&=-\left.\frac{\partial \boldsymbol F}{\partial \boldsymbol \epsilon}\right|_0,\\
 \boldsymbol D_{u u}&=-\left.\frac{\partial \boldsymbol F}{\partial \dot{\boldsymbol u}}\right|_0,&\boldsymbol D_{u \epsilon}&=-\left.\frac{\partial \boldsymbol F}{\partial \dot{\boldsymbol \epsilon}}\right|_0.
 \end{aligned}
 \label{eq:s-particle-blocks}
\end{equation}
The subscripts \(u\) and \(\epsilon\) denote the particle and cell degrees of freedom, respectively. The first subscript identifies the equation of motion, and the second identifies the variable with respect to which the derivative is taken. For example, \(\boldsymbol K_{u\epsilon}\) describes how cell deformation affects the forces on the particles.

Using these definitions, we rewrite Eq.~\eqref{eq:s-force-taylor} as
\[
 \delta\boldsymbol F=-\boldsymbol K_{uu}\boldsymbol u-\boldsymbol K_{u\epsilon}\boldsymbol\epsilon
 -\boldsymbol D_{uu}\dot{\boldsymbol u}-\boldsymbol D_{u\epsilon}\dot{\boldsymbol\epsilon}.
\]
Substituting this expression into Eq.~\eqref{eq:s-particle-inc} and collecting the equations for all particles, we obtain
\begin{equation}
 \boxed{\boldsymbol M_{uu}\ddot{\boldsymbol u}+\boldsymbol D_{uu}\dot{\boldsymbol u}+\boldsymbol D_{u\epsilon}\dot{\boldsymbol\epsilon}
 +\boldsymbol K_{uu}\boldsymbol u+\boldsymbol K_{u\epsilon}\boldsymbol\epsilon=\boldsymbol 0.}
 \label{eq:s-particle-linear}
\end{equation}
Here, \(\boldsymbol M_{uu}\) is the mass matrix associated with the particle degrees of freedom.

\shead{C. Linearization of the stress conditions for the periodic cell}
We next linearize the stress conditions introduced in Sec.~S1. We collect the three shear stresses and the mean pressure into a column vector
\begin{equation}
 \boldsymbol s=\begin{pmatrix}\sigma_{xy}\\\sigma_{xz}\\\sigma_{yz}\\-\mathrm{tr}\,\boldsymbol \sigma/3\end{pmatrix},
 \label{eq:s-stress-vector}
\end{equation}
where \(\mathrm{tr}\,\boldsymbol\sigma=\sigma_{xx}+\sigma_{yy}+\sigma_{zz}\).

According to Eq.~\eqref{eq:s-stress}, the internal stress depends on the interparticle forces, relative particle positions, particle velocities, and cell volume. We can therefore write
\[
 \boldsymbol s=\boldsymbol s(\boldsymbol u,\boldsymbol \epsilon,\dot{\boldsymbol u},\dot{\boldsymbol \epsilon}).
\]
Expanding \(\boldsymbol s\) about the force-balanced state to first order gives
\begin{equation}
 \begin{aligned}
 \delta\boldsymbol s&=\boldsymbol s-\boldsymbol s^0\\
 &=\left.\frac{\partial\boldsymbol s}{\partial\boldsymbol u}\right|_0\boldsymbol u
 +\left.\frac{\partial\boldsymbol s}{\partial\boldsymbol\epsilon}\right|_0\boldsymbol\epsilon\\
 &\quad+\left.\frac{\partial\boldsymbol s}{\partial\dot{\boldsymbol u}}\right|_0\dot{\boldsymbol u}
 +\left.\frac{\partial\boldsymbol s}{\partial\dot{\boldsymbol\epsilon}}\right|_0\dot{\boldsymbol\epsilon}.
 \end{aligned}
 \label{eq:s-stress-taylor}
\end{equation}
The kinetic contribution to the stress in Eq.~\eqref{eq:s-stress},
\[
 -\frac{1}{V}\sum_i m_i\boldsymbol v_i\boldsymbol v_i^{\mathrm T},
\]
is of second order since each \(\boldsymbol v_i\) is a first-order quantity. Thus, the velocity-dependent terms in Eq.~\eqref{eq:s-stress-taylor} arise solely from the viscous contact forces.

We apply an oscillatory stress only in the \(xz\) direction while keeping the mean pressure and the other two shear stresses constant. The change in the internal stress must equal the change in the applied stress, \(\delta\boldsymbol s_{\mathrm{ext}}\). Hence,
\begin{equation}
 \delta\boldsymbol s=\delta\boldsymbol s_{\mathrm{ext}}=\begin{pmatrix}0\\\delta\sigma_{xz}(t)\\0\\0\end{pmatrix}.
 \label{eq:s-stress-increment}
\end{equation}

The generalized force conjugate to each cell strain is the corresponding stress multiplied by the cell volume. For example, the work done by the oscillatory shear stress during an infinitesimal shear deformation \(\mathrm d\gamma_{xz}\) is
\[
 \mathrm dW=V\delta\sigma_{xz}(t)\,\mathrm d\gamma_{xz}.
\]
We therefore multiply Eq.~\eqref{eq:s-stress-taylor} by the reference volume \(V\) and define the stiffness and damping matrices associated with the cell as
\begin{equation}
 \begin{aligned}
 \boldsymbol K_{\epsilon u}&=V\left.\frac{\partial \boldsymbol s}{\partial \boldsymbol u}\right|_0,&\boldsymbol K_{\epsilon \epsilon}&=V\left.\frac{\partial \boldsymbol s}{\partial \boldsymbol \epsilon}\right|_0,\\
 \boldsymbol D_{\epsilon u}&=V\left.\frac{\partial \boldsymbol s}{\partial \dot{\boldsymbol u}}\right|_0,&\boldsymbol D_{\epsilon \epsilon}&=V\left.\frac{\partial \boldsymbol s}{\partial \dot{\boldsymbol \epsilon}}\right|_0.
 \end{aligned}
 \label{eq:s-cell-blocks}
\end{equation}
Using these definitions, we obtain
\[
 V\delta\boldsymbol s=\boldsymbol K_{\epsilon u}\boldsymbol u+\boldsymbol K_{\epsilon\epsilon}\boldsymbol\epsilon
 +\boldsymbol D_{\epsilon u}\dot{\boldsymbol u}+\boldsymbol D_{\epsilon\epsilon}\dot{\boldsymbol\epsilon}.
\]
Substituting Eq.~\eqref{eq:s-stress-increment} into this expression gives the linearized stress conditions,
\begin{equation}
 \boxed{\boldsymbol D_{\epsilon u}\dot{\boldsymbol u}+\boldsymbol D_{\epsilon\epsilon}\dot{\boldsymbol \epsilon}
 +\boldsymbol K_{\epsilon u}\boldsymbol u+\boldsymbol K_{\epsilon\epsilon}\boldsymbol \epsilon=V\delta\boldsymbol s_{\mathrm{ext}}}.
 \label{eq:s-cell-linear}
\end{equation}
No second time derivatives of the cell strains appear because the cell has no inertia.

Equation~\eqref{eq:s-cell-linear} is the linearized form of Eq.~\eqref{eq:s-cell-solve}. Evaluating Eq.~\eqref{eq:s-cell-viscosity} in the force-balanced state gives
\begin{equation}
 \boldsymbol D_{\epsilon\epsilon}=\sum_{i<j}\eta_{ij}^0\boldsymbol g_{ij}^0(\boldsymbol g_{ij}^0)^{\mathrm T}.
 \label{eq:s-cell-compression}
\end{equation}

\shead{D. Coupled equations of motion for the particles and the cell}
We now combine the particle equations of motion [Eq.~\eqref{eq:s-particle-linear}] and the stress conditions for the cell [Eq.~\eqref{eq:s-cell-linear}]. For the generalized displacement vector \(\boldsymbol q\) defined in Eq.~\eqref{eq:s-coordinates}, we introduce the mass, damping, and stiffness matrices
\begin{equation}
 \boldsymbol M=\begin{pmatrix}
 \boldsymbol M_{uu}&\boldsymbol 0\\
 \boldsymbol 0&\boldsymbol 0
 \end{pmatrix},
 \label{eq:s-mass}
\end{equation}
\begin{equation}
 \boldsymbol D=\begin{pmatrix}
 \boldsymbol D_{uu}&\boldsymbol D_{u\epsilon}\\
 \boldsymbol D_{\epsilon u}&\boldsymbol D_{\epsilon\epsilon}
 \end{pmatrix},
 \label{eq:s-damping}
\end{equation}
\begin{equation}
 \boldsymbol K=\begin{pmatrix}
 \boldsymbol K_{uu}&\boldsymbol K_{u\epsilon}\\
 \boldsymbol K_{\epsilon u}&\boldsymbol K_{\epsilon\epsilon}
 \end{pmatrix}.
 \label{eq:s-stiffness}
\end{equation}
The blocks of \(\boldsymbol D\) and \(\boldsymbol K\) are defined in Eqs.~\eqref{eq:s-particle-blocks} and \eqref{eq:s-cell-blocks}, and \(\boldsymbol 0\) denotes a zero matrix of the appropriate dimensions. For the configurations analyzed in Figs.~\compliancefig--\directionsfig{}, the dimensions of the \(uu\), \(u\epsilon\), \(\epsilon u\), and \(\epsilon\epsilon\) blocks are \(765\times765\), \(765\times4\), \(4\times765\), and \(4\times4\), respectively.

The four blocks of \(\boldsymbol K\) describe how particle displacements and cell deformation affect the forces and stresses. The block \(\boldsymbol K_{uu}\) is the Hessian of the potential energy with respect to the particle coordinates at fixed cell shape and volume. The off-diagonal blocks \(\boldsymbol K_{u\epsilon}\) and \(\boldsymbol K_{\epsilon u}\) describe how cell deformation affects the forces on the particles and how nonaffine particle displacements affect the internal stress, respectively. The block \(\boldsymbol K_{\epsilon\epsilon}\) describes the change in internal stress due to cell deformation at fixed nonaffine displacements. Under finite initial stress, changes in the relative particle positions and cell volume also contribute to the internal stress [Eq.~\eqref{eq:s-stress}]. Consequently, the full stiffness matrix need not be symmetric.

Using these matrices, we write the coupled equations of motion under a small oscillatory shear stress as
\begin{equation}
 \boxed{\boldsymbol M\ddot{\boldsymbol q}+\boldsymbol D\dot{\boldsymbol q}+\boldsymbol K\boldsymbol q=V\delta\sigma_{xz}(t)\boldsymbol e_{xz}.}
 \label{eq:s-motion}
\end{equation}
Here, \(\boldsymbol e_{xz}\) is the unit vector corresponding to the \(xz\) shear strain in \(\boldsymbol q\),
\begin{equation}
 \boldsymbol e_{xz}=\left(\underbrace{0,\ldots,0}_{3N-3},0,1,0,0\right)^{\mathrm T}.
 \label{eq:s-readout}
\end{equation}
As shown on the right-hand side of Eq.~\eqref{eq:s-motion}, the applied oscillatory stress acts directly on the cell. Through the off-diagonal blocks of \(\boldsymbol K\) and \(\boldsymbol D\), cell deformation induces nonaffine particle motion, which in turn changes the internal stress.

\shead{E. Background drag and fluid viscosity}
To isolate the effect of dissipation, we use the same configurations of Hertzian spheres as in Fig.~\compliancefig{} of the main text. We replace contact damping with drag on the particles relative to the background flow and viscous stresses in the fluid itself. In Fig.~\fluidfig(a) of the End Matter, the upper panel shows the storage compliance \(J'_{xz}\) for comparison with Fig.~\compliancefig(a), and the lower panel shows the loss compliance \(J''_{xz}\) for comparison with Fig.~\compliancefig(b). We use the same fluid damping model for the binary Lennard-Jones mixture in Fig.~\fluidfig(b).

The background fluid deforms affinely with the periodic cell. The velocity of particle \(i\) relative to the background flow is therefore its nonaffine velocity,
\[
 \boldsymbol v_i=\dot{\boldsymbol r}_i-\boldsymbol\kappa\boldsymbol r_i.
\]
To remove the contribution of uniform translation, we subtract the mean nonaffine velocity from the nonaffine velocity of each particle. The resulting drag force is
\begin{equation}
 \boldsymbol F_i^{\mathrm{drag}}=-\zeta\left(\boldsymbol v_i-\overline{\boldsymbol v}\right),\qquad
 \overline{\boldsymbol v}=\frac{1}{N}\sum_{j=1}^{N}\boldsymbol v_j,
 \label{eq:s-drag-force}
\end{equation}
where \(\zeta\) is the drag coefficient.

In the linear response regime, Eq.~\eqref{eq:s-velocity} gives \(\boldsymbol v_i=\dot{\boldsymbol u}_i\). Thus,
\[
 \boldsymbol F_i^{\mathrm{drag}}=-\zeta\left(\dot{\boldsymbol u}_i-\frac{1}{N}\sum_{j=1}^{N}\dot{\boldsymbol u}_j\right).
\]
Differentiating this expression with respect to the nonaffine velocities, we obtain
\begin{equation}
 -\frac{\partial\boldsymbol F_i^{\mathrm{drag}}}{\partial\dot{\boldsymbol u}_j}
 =\zeta\left(\delta_{ij}-\frac{1}{N}\right)\boldsymbol I_3,
 \label{eq:s-drag-derivative}
\end{equation}
where \(\delta_{ij}\) is the Kronecker delta and \(\boldsymbol I_3\) is the \(3\times3\) identity matrix.

As described in Sec.~S2 A, we exclude the three uniform translations from the particle degrees of freedom. The remaining velocities satisfy
\[
 \sum_{j=1}^{N}\dot{\boldsymbol u}_j=\boldsymbol 0.
\]
The drag force on each particle then reduces to
\[
 \boldsymbol F_i^{\mathrm{drag}}=-\zeta\dot{\boldsymbol u}_i.
\]
Thus, all \(3N-3\) independent particle degrees of freedom have the same damping coefficient \(\zeta\). In an orthonormal basis for these degrees of freedom, Eq.~\eqref{eq:s-particle-blocks} gives
\begin{equation}
 \boldsymbol D_{uu}=-\frac{\partial\boldsymbol F^{\mathrm{drag}}}{\partial\dot{\boldsymbol u}}
 =\zeta\boldsymbol I_{3N-3}.
 \label{eq:s-drag-particle}
\end{equation}

We next consider the viscous stresses in the fluid. Let \(\sigma_{\alpha\beta}^{\mathrm p}\) and \(p^{\mathrm p}\) denote the particle contributions to the shear stresses and mean pressure, respectively. We calculate these quantities from Eq.~\eqref{eq:s-stress} using only the elastic interparticle forces. The fluid contributes an additional shear stress \(\eta_f\kappa_{\alpha\beta}\) and pressure \(-\eta_b\dot V/V\), where \(\eta_f\) and \(\eta_b\) are the shear and bulk viscosities, respectively. The total shear stresses and mean pressure are therefore
\begin{equation}
 \begin{aligned}
 \sigma_{\alpha\beta}&=\sigma_{\alpha\beta}^{\mathrm p}+\eta_f\kappa_{\alpha\beta},\\
 p&=p^{\mathrm p}-\eta_b\frac{\dot V}{V},
 \end{aligned}
 \label{eq:s-drag-stress}
\end{equation}
where \(\alpha\beta=xy,xz,yz\).

Under stress control, the total stresses must match the imposed external stresses. Solving Eq.~\eqref{eq:s-drag-stress} for the cell deformation rates gives
\begin{equation}
 \begin{aligned}
 \kappa_{\alpha\beta}&=\frac{\sigma_{\alpha\beta}-\sigma_{\alpha\beta}^{\mathrm p}}{\eta_f},\\
 -\frac{\dot V}{V}&=\frac{p-p^{\mathrm p}}{\eta_b}.
 \end{aligned}
 \label{eq:s-drag-rates}
\end{equation}

To obtain the damping matrix associated with cell deformation, we write the viscous contribution to the stress vector as
\[
 \boldsymbol s^{\mathrm{vis}}=
 \begin{pmatrix}
 \eta_f\kappa_{xy}\\
 \eta_f\kappa_{xz}\\
 \eta_f\kappa_{yz}\\
 -\eta_b\dot V/V
 \end{pmatrix}
 =
 \begin{pmatrix}
 \eta_f&0&0&0\\
 0&\eta_f&0&0\\
 0&0&\eta_f&0\\
 0&0&0&\eta_b
 \end{pmatrix}
 \boldsymbol w.
\]
Since \(\boldsymbol w=\dot{\boldsymbol\epsilon}\) to first order, Eq.~\eqref{eq:s-cell-blocks} gives
\begin{equation}
 \boldsymbol D_{\epsilon\epsilon}
 =V\frac{\partial\boldsymbol s^{\mathrm{vis}}}{\partial\dot{\boldsymbol\epsilon}}
 =V
 \begin{pmatrix}
 \eta_f&0&0&0\\
 0&\eta_f&0&0\\
 0&0&\eta_f&0\\
 0&0&0&\eta_b
 \end{pmatrix}.
 \label{eq:s-drag-cell}
\end{equation}

Finally, the drag forces depend only on the nonaffine particle velocities, whereas the viscous stresses in the fluid depend only on the cell deformation rates. The off-diagonal blocks of the damping matrix therefore vanish,
\begin{equation}
 \begin{aligned}
 \boldsymbol D_{u\epsilon}&=-\frac{\partial\boldsymbol F^{\mathrm{drag}}}{\partial\dot{\boldsymbol\epsilon}}=\boldsymbol 0,\\
 \boldsymbol D_{\epsilon u}&=V\frac{\partial\boldsymbol s^{\mathrm{vis}}}{\partial\dot{\boldsymbol u}}=\boldsymbol 0.
 \end{aligned}
 \label{eq:s-drag-cross}
\end{equation}
Combining Eqs.~\eqref{eq:s-drag-particle}, \eqref{eq:s-drag-cell}, and~\eqref{eq:s-drag-cross}, we obtain the full damping matrix,
\[
 \boldsymbol D=
 \begin{pmatrix}
 \zeta\boldsymbol I_{3N-3}&\boldsymbol 0&\boldsymbol 0\\
 \boldsymbol 0&V\eta_f\boldsymbol I_3&\boldsymbol 0\\
 \boldsymbol 0&\boldsymbol 0&V\eta_b
 \end{pmatrix}.
\]
For a given particle configuration, changing the dissipation mechanism leaves the mass matrix \(\boldsymbol M\) and the stiffness matrix \(\boldsymbol K\) unchanged. We therefore obtain the complex compliance \(J^*(\omega)\) for background drag and fluid viscosity by substituting this damping matrix into Eq.~\eqref{eq:s-response}, derived in Sec.~S3 A.

\shead{S3. Complex compliance and modal decomposition}
In this section, we calculate the complex compliance from the linearized equations of motion derived in Sec.~S2. We first express the complex compliance in terms of the mass, damping, and stiffness matrices. We then decompose it into contributions from individual modes to examine how each mode contributes to the viscoelastic response.

\shead{A. Derivation of the complex compliance}
We start from a force-balanced state under a static shear stress \(\sigma\). We apply a small oscillatory shear stress in the \(xz\) direction,
\begin{equation}
 \delta\sigma_{xz}(t)=\hat{\sigma}\sin\omega t,
 \label{eq:s-oscillatory-stress}
\end{equation}
where \(\hat{\sigma}\) and \(\omega\) are the stress amplitude and angular frequency, respectively. We keep the mean pressure \(p\) and the other two shear stresses \(\sigma_{xy}\) and \(\sigma_{yz}\) constant.

From Eq.~\eqref{eq:s-motion}, the generalized displacement vector \(\boldsymbol q\) obeys
\begin{equation}
 \boldsymbol M\ddot{\boldsymbol q}+\boldsymbol D\dot{\boldsymbol q}+\boldsymbol K\boldsymbol q=V\delta\sigma_{xz}(t)\boldsymbol e_{xz}.
 \label{eq:s-forced}
\end{equation}
Here, \(\boldsymbol M\), \(\boldsymbol D\), and \(\boldsymbol K\) are the mass, damping, and stiffness matrices, respectively, evaluated at the initial force-balanced state. The volume \(V\) is also evaluated at this state.

Since Eq.~\eqref{eq:s-forced} is linear and its coefficients are constant, the steady-state response oscillates at the same angular frequency as the applied stress. Assuming that the initial state is stable and the transient motion has decayed, we write the stress and displacement as
\begin{equation}
 \begin{aligned}
 \delta\sigma_{xz}(t)&=\operatorname{Im}\left[\hat{\sigma}e^{i\omega t}\right],\\
 \boldsymbol q(t)&=\operatorname{Im}\left[\hat{\boldsymbol q}e^{i\omega t}\right],
 \end{aligned}
 \label{eq:s-ansatz}
\end{equation}
where \(\hat{\boldsymbol q}\) is the complex amplitude of the generalized displacement vector and \(\operatorname{Im}\) denotes the imaginary part.

Taking the first and second time derivatives of \(\boldsymbol q(t)\), we obtain
\[
 \begin{aligned}
 \dot{\boldsymbol q}(t)&=\operatorname{Im}\left[i\omega\hat{\boldsymbol q}e^{i\omega t}\right],\\
 \ddot{\boldsymbol q}(t)&=\operatorname{Im}\left[-\omega^2\hat{\boldsymbol q}e^{i\omega t}\right].
 \end{aligned}
\]
Substituting these expressions into Eq.~\eqref{eq:s-forced} and equating the complex amplitudes on both sides gives
\[
 -\omega^2\boldsymbol M\hat{\boldsymbol q}+i\omega\boldsymbol D\hat{\boldsymbol q}+\boldsymbol K\hat{\boldsymbol q}
 =V\hat{\sigma}\boldsymbol e_{xz}.
\]
Collecting the terms proportional to \(\hat{\boldsymbol q}\), we obtain
\begin{equation}
 \left(\boldsymbol K+i\omega\boldsymbol D-\omega^2\boldsymbol M\right)\hat{\boldsymbol q}=V\hat{\sigma}\boldsymbol e_{xz}.
 \label{eq:s-harmonic}
\end{equation}
Solving for \(\hat{\boldsymbol q}\) gives
\begin{equation}
 \hat{\boldsymbol q}=V\hat{\sigma}\left(\boldsymbol K+i\omega\boldsymbol D-\omega^2\boldsymbol M\right)^{-1}\boldsymbol e_{xz}.
 \label{eq:s-displacement-amplitude}
\end{equation}
This vector contains the complex amplitudes of both the nonaffine particle displacements and the cell strains.

We now extract the \(xz\) shear strain from \(\boldsymbol q\). Since \(\boldsymbol e_{xz}\) is the unit vector corresponding to the \(xz\) shear strain [Eq.~\eqref{eq:s-readout}],
\[
 \begin{aligned}
 \delta\gamma_{xz}(t)&=\boldsymbol e_{xz}^{\mathrm T}\boldsymbol q(t)\\
 &=\operatorname{Im}\left[\boldsymbol e_{xz}^{\mathrm T}\hat{\boldsymbol q}e^{i\omega t}\right].
 \end{aligned}
\]
Thus, the complex amplitude of the shear strain is \(\boldsymbol e_{xz}^{\mathrm T}\hat{\boldsymbol q}\).

The complex compliance \(J^*(\omega)\) is the ratio of the complex strain amplitude to the complex stress amplitude. Using Eq.~\eqref{eq:s-displacement-amplitude}, we obtain
\begin{equation}
 \boxed{\begin{aligned}
 J^*(\omega)&=\frac{\boldsymbol e_{xz}^{\mathrm T}\hat{\boldsymbol q}}{\hat{\sigma}}\\
 &=V\boldsymbol e_{xz}^{\mathrm T}\left(\boldsymbol K+i\omega\boldsymbol D-\omega^2\boldsymbol M\right)^{-1}\boldsymbol e_{xz}.
 \end{aligned}}
 \label{eq:s-response}
\end{equation}
The stress amplitude \(\hat{\sigma}\) cancels out, so \(J^*(\omega)\) is independent of the applied stress amplitude in the linear response regime.

We next relate the complex compliance to the amplitude and phase of the strain response. Let \(\hat{\gamma}\) be the strain amplitude and \(\delta\) the phase lag of the strain relative to the applied stress. We can then write the shear strain as
\[
 \begin{aligned}
 \delta\gamma_{xz}(t)&=\hat{\gamma}\sin(\omega t-\delta)\\
 &=\operatorname{Im}\left[\hat{\gamma}e^{i(\omega t-\delta)}\right]\\
 &=\operatorname{Im}\left[\hat{\gamma}e^{-i\delta}e^{i\omega t}\right].
 \end{aligned}
\]
The complex strain amplitude is therefore
\[
 \boldsymbol e_{xz}^{\mathrm T}\hat{\boldsymbol q}=\hat{\gamma}e^{-i\delta}.
\]
Substituting this expression into Eq.~\eqref{eq:s-response}, we obtain
\[
 \begin{aligned}
 J^*(\omega)&=\frac{\hat{\gamma}}{\hat{\sigma}}e^{-i\delta}\\
 &=\frac{\hat{\gamma}}{\hat{\sigma}}\left(\cos\delta-i\sin\delta\right).
 \end{aligned}
\]
With the time dependence \(e^{i\omega t}\), we define the storage compliance \(J'(\omega)\) and the loss compliance \(J''(\omega)\) by
\begin{equation}
 J^*(\omega)=J'(\omega)-iJ''(\omega).
 \label{eq:s-sign}
\end{equation}
Comparing the real and imaginary parts gives
\begin{equation}
 \boxed{\begin{aligned}
 J'(\omega)&=\frac{\hat{\gamma}}{\hat{\sigma}}\cos\delta,\\
 J''(\omega)&=\frac{\hat{\gamma}}{\hat{\sigma}}\sin\delta,\\
 \tan\delta&=\frac{J''(\omega)}{J'(\omega)}.
 \end{aligned}}
 \label{eq:s-components}
\end{equation}
The storage compliance \(J'\) describes the component of the strain response in phase with the applied stress. The loss compliance \(J''\) describes the component that lags behind the stress by \(\pi/2\). Their ratio, the loss tangent \(\tan\delta\), characterizes the phase lag of the strain response.

\shead{B. Rewriting the equations of motion as a first-order system}
Equation~\eqref{eq:s-response} gives the complex compliance at each angular frequency. To examine how individual modes contribute to the complex compliance, we first need to determine the modes of the coupled particle--cell system. For this purpose, we rewrite the equations of motion [Eq.~\eqref{eq:s-forced}] as a system of first-order differential equations.

Since the particles have inertia, their equations of motion are second order in time [Eq.~\eqref{eq:s-particle-linear}]. We therefore need both the particle displacements and velocities to specify their initial state. The periodic cell, on the other hand, has no inertia, and its stress conditions are first order in time [Eq.~\eqref{eq:s-cell-linear}]. For the cell, it is sufficient to specify the initial strains.

In Eq.~\eqref{eq:s-coordinates}, we defined the generalized displacement vector as
\[
 \boldsymbol q=\begin{pmatrix}\boldsymbol u\\\boldsymbol\epsilon\end{pmatrix},
\]
where \(\boldsymbol u\) and \(\boldsymbol\epsilon\) are the nonaffine particle displacements and the cell strains, respectively. In the linear response regime, the nonaffine particle velocities are given by Eq.~\eqref{eq:s-velocity},
\[
 \boldsymbol v=\dot{\boldsymbol u}.
\]
We collect these three quantities into a state vector \(\boldsymbol y\). The state vector and its time derivative are
\begin{equation}
 \boldsymbol y=\begin{pmatrix}\boldsymbol u\\\boldsymbol v\\\boldsymbol\epsilon\end{pmatrix},\qquad
 \dot{\boldsymbol y}=\begin{pmatrix}\dot{\boldsymbol u}\\\dot{\boldsymbol v}\\\dot{\boldsymbol\epsilon}\end{pmatrix}.
 \label{eq:s-state}
\end{equation}

As described in Sec.~S2 A, removing the three uniform translations leaves \(3N-3\) particle degrees of freedom. Both \(\boldsymbol u\) and \(\boldsymbol v\) therefore have \(3N-3\) components. Since the cell has four strain degrees of freedom [Eq.~\eqref{eq:s-coordinates}], the dimensions of the two vectors are
\[
 \begin{aligned}
 \dim\boldsymbol q&=(3N-3)+4,\\
 \dim\boldsymbol y&=2(3N-3)+4.
 \end{aligned}
\]
For \(N=256\), these dimensions are 769 and 1534, respectively.

To determine how the system evolves in time, we need to express \(\dot{\boldsymbol y}\) in terms of the current state \(\boldsymbol y\) and the applied stress \(\delta\sigma_{xz}(t)\).

The time derivative of the particle displacement is already given by Eq.~\eqref{eq:s-velocity},
\[
 \dot{\boldsymbol u}=\boldsymbol v.
\]
To determine the particle accelerations, we use the linearized equations of motion derived in Sec.~S2 B [Eq.~\eqref{eq:s-particle-linear}],
\[
 \boldsymbol M_{uu}\ddot{\boldsymbol u}+\boldsymbol D_{uu}\dot{\boldsymbol u}
 +\boldsymbol D_{u\epsilon}\dot{\boldsymbol\epsilon}
 +\boldsymbol K_{uu}\boldsymbol u+\boldsymbol K_{u\epsilon}\boldsymbol\epsilon=\boldsymbol 0.
\]
Substituting \(\dot{\boldsymbol u}=\boldsymbol v\) and \(\ddot{\boldsymbol u}=\dot{\boldsymbol v}\) gives
\[
 \boldsymbol M_{uu}\dot{\boldsymbol v}+\boldsymbol D_{uu}\boldsymbol v
 +\boldsymbol D_{u\epsilon}\dot{\boldsymbol\epsilon}
 +\boldsymbol K_{uu}\boldsymbol u+\boldsymbol K_{u\epsilon}\boldsymbol\epsilon=\boldsymbol 0.
\]
Collecting the time derivatives on the left-hand side, we obtain
\[
 \boldsymbol M_{uu}\dot{\boldsymbol v}+\boldsymbol D_{u\epsilon}\dot{\boldsymbol\epsilon}
 =-\boldsymbol K_{uu}\boldsymbol u-\boldsymbol D_{uu}\boldsymbol v-\boldsymbol K_{u\epsilon}\boldsymbol\epsilon.
\]
Solving for the particle accelerations gives
\[
 \dot{\boldsymbol v}=-\boldsymbol M_{uu}^{-1}
 \big(\boldsymbol K_{uu}\boldsymbol u+\boldsymbol D_{uu}\boldsymbol v
 +\boldsymbol K_{u\epsilon}\boldsymbol\epsilon+\boldsymbol D_{u\epsilon}\dot{\boldsymbol\epsilon}\big).
\]
The particle displacements \(\boldsymbol u\), particle velocities \(\boldsymbol v\), and cell strains \(\boldsymbol\epsilon\) are all included in the state vector \(\boldsymbol y\) [Eq.~\eqref{eq:s-state}]. However, the cell strain rates \(\dot{\boldsymbol\epsilon}\) are still unknown. When \(\boldsymbol D_{u\epsilon}\neq\boldsymbol 0\), we must first determine these rates to calculate the particle accelerations.

Under stress control, the periodic cell deforms so that the internal stress matches the applied external stress. We therefore determine the cell strain rates from the linearized stress conditions derived in Sec.~S2 C [Eq.~\eqref{eq:s-cell-linear}],
\[
 \boldsymbol D_{\epsilon u}\dot{\boldsymbol u}+\boldsymbol D_{\epsilon\epsilon}\dot{\boldsymbol\epsilon}
 +\boldsymbol K_{\epsilon u}\boldsymbol u+\boldsymbol K_{\epsilon\epsilon}\boldsymbol\epsilon
 =V\delta\boldsymbol s_{\mathrm{ext}}(t).
\]
Since we apply an oscillatory stress in the \(xz\) direction while keeping the other two shear stresses and the mean pressure constant, Eq.~\eqref{eq:s-stress-increment} gives
\[
 \delta\boldsymbol s_{\mathrm{ext}}(t)=\begin{pmatrix}0\\\delta\sigma_{xz}(t)\\0\\0\end{pmatrix}
 =\boldsymbol c\,\delta\sigma_{xz}(t),
\]
where
\[
 \boldsymbol c=\begin{pmatrix}0\\1\\0\\0\end{pmatrix}.
\]
The second component corresponds to the \(xz\) shear stress, as defined in Eq.~\eqref{eq:s-stress-vector}.

Substituting this expression and \(\dot{\boldsymbol u}=\boldsymbol v\) into Eq.~\eqref{eq:s-cell-linear} gives
\[
 \boldsymbol D_{\epsilon u}\boldsymbol v+\boldsymbol D_{\epsilon\epsilon}\dot{\boldsymbol\epsilon}
 +\boldsymbol K_{\epsilon u}\boldsymbol u+\boldsymbol K_{\epsilon\epsilon}\boldsymbol\epsilon
 =V\boldsymbol c\,\delta\sigma_{xz}(t).
\]
Isolating the term containing the cell strain rates, we obtain
\[
 \boldsymbol D_{\epsilon\epsilon}\dot{\boldsymbol\epsilon}
 =-\boldsymbol K_{\epsilon u}\boldsymbol u-\boldsymbol D_{\epsilon u}\boldsymbol v
 -\boldsymbol K_{\epsilon\epsilon}\boldsymbol\epsilon+V\boldsymbol c\,\delta\sigma_{xz}(t).
\]
Multiplying both sides by \(\boldsymbol D_{\epsilon\epsilon}^{-1}\) from the left gives
\[
 \dot{\boldsymbol\epsilon}=\boldsymbol D_{\epsilon\epsilon}^{-1}
 \big(-\boldsymbol K_{\epsilon u}\boldsymbol u-\boldsymbol D_{\epsilon u}\boldsymbol v
 -\boldsymbol K_{\epsilon\epsilon}\boldsymbol\epsilon+V\boldsymbol c\,\delta\sigma_{xz}(t)\big).
\]
The right-hand side depends only on the current state and the applied stress. We can therefore calculate the cell strain rates directly from these quantities. Substituting the resulting strain rates into the equation for \(\dot{\boldsymbol v}\) gives the particle accelerations. We now have all three components of \(\dot{\boldsymbol y}\).

To perform these calculations in a single matrix equation, we collect the terms containing \(\dot{\boldsymbol u}\), \(\dot{\boldsymbol v}\), and \(\dot{\boldsymbol\epsilon}\) on the left-hand side and those containing \(\boldsymbol u\), \(\boldsymbol v\), \(\boldsymbol\epsilon\), and \(\delta\sigma_{xz}(t)\) on the right-hand side. Arranging the variables in the order defined in Eq.~\eqref{eq:s-state}, we obtain
\begin{equation}
 \begin{aligned}
 &\underbrace{\begin{pmatrix}
 \boldsymbol I&\boldsymbol 0&\boldsymbol 0\\
 \boldsymbol 0&\boldsymbol M_{uu}&\boldsymbol D_{u\epsilon}\\
 \boldsymbol 0&\boldsymbol 0&\boldsymbol D_{\epsilon\epsilon}
 \end{pmatrix}}_{\boldsymbol A}
 \underbrace{\begin{pmatrix}\dot{\boldsymbol u}\\\dot{\boldsymbol v}\\\dot{\boldsymbol\epsilon}\end{pmatrix}}_{\dot{\boldsymbol y}}\\[8pt]
 &=\underbrace{\begin{pmatrix}
 \boldsymbol 0&\boldsymbol I&\boldsymbol 0\\
 -\boldsymbol K_{uu}&-\boldsymbol D_{uu}&-\boldsymbol K_{u\epsilon}\\
 -\boldsymbol K_{\epsilon u}&-\boldsymbol D_{\epsilon u}&-\boldsymbol K_{\epsilon\epsilon}
 \end{pmatrix}}_{\boldsymbol B}
 \underbrace{\begin{pmatrix}\boldsymbol u\\\boldsymbol v\\\boldsymbol\epsilon\end{pmatrix}}_{\boldsymbol y}
 +\underbrace{V\begin{pmatrix}\boldsymbol 0\\\boldsymbol 0\\\boldsymbol c\end{pmatrix}}_{\boldsymbol f_{xz}}
 \delta\sigma_{xz}(t).
 \end{aligned}
 \label{eq:s-blocks}
\end{equation}
Here, \(\boldsymbol I\) is the \((3N-3)\times(3N-3)\) identity matrix, and \(\boldsymbol 0\) denotes a zero matrix or vector of the appropriate dimension. The blocks of the mass, damping, and stiffness matrices are those defined in Eqs.~\eqref{eq:s-mass}--\eqref{eq:s-stiffness}.

Using the notation introduced in Eq.~\eqref{eq:s-blocks}, we can write
\[
 \boldsymbol A\dot{\boldsymbol y}=\boldsymbol B\boldsymbol y+\boldsymbol f_{xz}\delta\sigma_{xz}(t).
\]
Since \(\boldsymbol A\) is block upper triangular, its determinant is the product of the determinants of its diagonal blocks,
\[
 \begin{aligned}
 \det\boldsymbol A&=\det\boldsymbol I\,\det\boldsymbol M_{uu}\,\det\boldsymbol D_{\epsilon\epsilon}\\
 &=\det\boldsymbol M_{uu}\,\det\boldsymbol D_{\epsilon\epsilon}.
 \end{aligned}
\]
Thus, \(\boldsymbol A\) is invertible if both the particle mass matrix \(\boldsymbol M_{uu}\) and the cell damping matrix \(\boldsymbol D_{\epsilon\epsilon}\) are invertible. We can then solve for \(\dot{\boldsymbol y}\) by multiplying both sides of Eq.~\eqref{eq:s-blocks} by \(\boldsymbol A^{-1}\) from the left,
\[
 \begin{aligned}
 \boldsymbol A^{-1}\boldsymbol A\dot{\boldsymbol y}
 &=\boldsymbol A^{-1}\left[\boldsymbol B\boldsymbol y+\boldsymbol f_{xz}\delta\sigma_{xz}(t)\right],\\
 \dot{\boldsymbol y}&=\boldsymbol A^{-1}\boldsymbol B\boldsymbol y
 +\boldsymbol A^{-1}\boldsymbol f_{xz}\delta\sigma_{xz}(t).
 \end{aligned}
\]
Defining
\[
 \boldsymbol L=\boldsymbol A^{-1}\boldsymbol B,\qquad
 \boldsymbol b_{xz}=\boldsymbol A^{-1}\boldsymbol f_{xz},
\]
we obtain a system of first-order differential equations,
\begin{equation}
 \boxed{\dot{\boldsymbol y}=\boldsymbol L\boldsymbol y+\boldsymbol b_{xz}\delta\sigma_{xz}(t).}
 \label{eq:s-first}
\end{equation}

In the absence of the oscillatory stress, Eq.~\eqref{eq:s-first} reduces to
\[
 \dot{\boldsymbol y}=\boldsymbol L\boldsymbol y.
\]
The matrix \(\boldsymbol L\) therefore determines how the coupled particle--cell system evolves in time. We refer to \(\boldsymbol L\) as the time evolution matrix. The vector \(\boldsymbol b_{xz}\) describes how the applied oscillatory stress drives the system.

For \(N=256\), \(\boldsymbol L\) is a \(1534\times1534\) matrix, and \(\boldsymbol b_{xz}\) has 1534 components. Both are independent of the angular frequency and amplitude of the applied oscillatory stress.

In the next section, we use the eigenvalues and eigenvectors of \(\boldsymbol L\) to express the complex compliance as a sum of contributions from individual modes.

\shead{C. Modal decomposition of the complex compliance}
In Sec.~S3 A, we calculated the complex compliance from the mass, damping, and stiffness matrices [Eq.~\eqref{eq:s-response}]. Here, we express the same compliance as a sum of contributions from individual modes. To do so, we first calculate the steady-state response of the state vector \(\boldsymbol y\) and then expand this response in the eigenvectors of the time evolution matrix \(\boldsymbol L\).

\shead{Steady-state response of the state vector}
In Sec.~S3 B, we derived the first-order equations of motion [Eq.~\eqref{eq:s-first}],
\[
 \dot{\boldsymbol y}=\boldsymbol L\boldsymbol y+\boldsymbol b_{xz}\delta\sigma_{xz}(t).
\]
As in Eq.~\eqref{eq:s-ansatz}, we express the applied oscillatory stress and the steady-state response in complex form,
\[
 \begin{aligned}
 \delta\sigma_{xz}(t)&=\operatorname{Im}\left[\hat{\sigma}e^{i\omega t}\right],\\
 \boldsymbol y(t)&=\operatorname{Im}\left[\hat{\boldsymbol y}e^{i\omega t}\right],
 \end{aligned}
\]
where \(\hat{\boldsymbol y}\) is the complex amplitude of the state vector. Taking the time derivative of \(\boldsymbol y(t)\) gives
\[
 \dot{\boldsymbol y}(t)=\operatorname{Im}\left[i\omega\hat{\boldsymbol y}e^{i\omega t}\right].
\]
Substituting these expressions into Eq.~\eqref{eq:s-first} and equating the complex amplitudes on both sides, we obtain
\[
 i\omega\hat{\boldsymbol y}=\boldsymbol L\hat{\boldsymbol y}+\boldsymbol b_{xz}\hat{\sigma}.
\]
Collecting the terms containing \(\hat{\boldsymbol y}\) on the left-hand side gives
\[
 i\omega\hat{\boldsymbol y}-\boldsymbol L\hat{\boldsymbol y}=\boldsymbol b_{xz}\hat{\sigma},
\]
or equivalently,
\[
 (i\omega\boldsymbol I-\boldsymbol L)\hat{\boldsymbol y}=\boldsymbol b_{xz}\hat{\sigma},
\]
where \(\boldsymbol I\) is the identity matrix of the same dimension as \(\boldsymbol L\). Solving for the complex amplitude of the state vector gives
\begin{equation}
 \boxed{\hat{\boldsymbol y}=(i\omega\boldsymbol I-\boldsymbol L)^{-1}\boldsymbol b_{xz}\hat{\sigma}.}
 \label{eq:s-state-response}
\end{equation}

\shead{Eigenvalues and right eigenvectors}
To determine how each mode contributes to the response in Eq.~\eqref{eq:s-state-response}, we first examine how the system evolves in the absence of the oscillatory stress. Setting \(\delta\sigma_{xz}(t)=0\) in Eq.~\eqref{eq:s-first} gives
\[
 \dot{\boldsymbol y}=\boldsymbol L\boldsymbol y.
\]
We seek a solution of the form
\[
 \boldsymbol y(t)=\boldsymbol r_n e^{s_nt},
\]
where \(\boldsymbol r_n\) describes the particle and cell motion of mode \(n\), and \(s_n\) determines its time dependence. Taking the time derivative gives
\[
 \dot{\boldsymbol y}(t)=s_n\boldsymbol r_n e^{s_nt}.
\]
Substituting these expressions into the equation of motion, we obtain
\[
 s_n\boldsymbol r_n e^{s_nt}=\boldsymbol L\boldsymbol r_n e^{s_nt}.
\]
Dividing both sides by \(e^{s_nt}\) gives
\begin{equation}
 \boxed{\boldsymbol L\boldsymbol r_n=s_n\boldsymbol r_n.}
 \label{eq:s-eigenvectors}
\end{equation}
Thus, \(s_n\) and \(\boldsymbol r_n\) are an eigenvalue and the corresponding right eigenvector of \(\boldsymbol L\).

To see how the eigenvalue determines the motion of each mode, we write
\[
 s_n=\operatorname{Re}s_n+i\operatorname{Im}s_n.
\]
The time dependence of the mode is then
\[
 e^{s_nt}=e^{(\operatorname{Re}s_n)t}e^{i(\operatorname{Im}s_n)t}.
\]
The real part of \(s_n\) determines whether the mode decays or grows, and the absolute value of its imaginary part gives the angular frequency of oscillation. In particular, if \(s_n\) is real and negative, the mode decays exponentially without oscillation,
\[
 \boldsymbol y(t)=\boldsymbol r_n e^{s_nt}.
\]
The relaxation rate of this mode is therefore \(-s_n\).

\shead{Diagonalization of the time evolution matrix}
For \(N=256\), the time evolution matrix \(\boldsymbol L\) has dimensions \(1534\times1534\) [Sec.~S3 B]. We assume that \(\boldsymbol L\) has 1534 linearly independent right eigenvectors. We arrange these eigenvectors as the columns of a matrix \(\boldsymbol P\) and the corresponding eigenvalues as the diagonal entries of a matrix \(\boldsymbol\Lambda\),
\begin{equation}
 \boldsymbol P=
 \begin{pmatrix}
 \vert&\vert&&\vert\\
 \boldsymbol r_1&\boldsymbol r_2&\cdots&\boldsymbol r_{1534}\\
 \vert&\vert&&\vert
 \end{pmatrix},\qquad
 \boldsymbol\Lambda=
 \begin{pmatrix}
 s_1&0&\cdots&0\\
 0&s_2&\cdots&0\\
 \vdots&\vdots&\ddots&\vdots\\
 0&0&\cdots&s_{1534}
 \end{pmatrix}.
 \label{eq:s-modal-basis}
\end{equation}
Applying Eq.~\eqref{eq:s-eigenvectors} to each column of \(\boldsymbol P\), we obtain
\[
 \begin{aligned}
 \boldsymbol L\boldsymbol P
 &=\begin{pmatrix}\boldsymbol L\boldsymbol r_1&\boldsymbol L\boldsymbol r_2&\cdots&\boldsymbol L\boldsymbol r_{1534}\end{pmatrix}\\
 &=\begin{pmatrix}s_1\boldsymbol r_1&s_2\boldsymbol r_2&\cdots&s_{1534}\boldsymbol r_{1534}\end{pmatrix}\\
 &=\boldsymbol P\boldsymbol\Lambda.
 \end{aligned}
\]
Since the columns of \(\boldsymbol P\) are linearly independent, \(\boldsymbol P\) is invertible. Multiplying both sides by \(\boldsymbol P^{-1}\) from the right gives
\[
 \boldsymbol L\boldsymbol P\boldsymbol P^{-1}=\boldsymbol P\boldsymbol\Lambda\boldsymbol P^{-1}.
\]
Using \(\boldsymbol P\boldsymbol P^{-1}=\boldsymbol I\), we obtain
\begin{equation}
 \boxed{\boldsymbol L=\boldsymbol P\boldsymbol\Lambda\boldsymbol P^{-1}.}
 \label{eq:s-diagonalization}
\end{equation}

\shead{Left eigenvectors and modal amplitudes}
The right eigenvectors describe the particle and cell motion of each mode. We next determine how much of each mode is present in a given state \(\boldsymbol y\).

Since the right eigenvectors form a basis, we can express the state vector as
\[
 \boldsymbol y=\sum_{n=1}^{1534}a_n\boldsymbol r_n,
\]
where \(a_n\) is the amplitude of mode \(n\). Using the matrix \(\boldsymbol P\) defined in Eq.~\eqref{eq:s-modal-basis}, we can write
\[
 \boldsymbol y=\boldsymbol P\begin{pmatrix}a_1\\a_2\\\vdots\\a_{1534}\end{pmatrix}.
\]
Multiplying both sides by \(\boldsymbol P^{-1}\) from the left gives
\[
 \begin{pmatrix}a_1\\a_2\\\vdots\\a_{1534}\end{pmatrix}=\boldsymbol P^{-1}\boldsymbol y.
\]
Thus, \(\boldsymbol P^{-1}\) converts the state vector into the amplitudes of the individual modes.

To see how this works, we denote the \(n\)th row of \(\boldsymbol P^{-1}\) by \(\boldsymbol l_n^{\mathrm T}\),
\[
 \boldsymbol P^{-1}=
 \begin{pmatrix}
 \rule[.5ex]{1.5em}{.4pt}&\boldsymbol l_1^{\mathrm T}&\rule[.5ex]{1.5em}{.4pt}\\
 \rule[.5ex]{1.5em}{.4pt}&\boldsymbol l_2^{\mathrm T}&\rule[.5ex]{1.5em}{.4pt}\\
 &\vdots&\\
 \rule[.5ex]{1.5em}{.4pt}&\boldsymbol l_{1534}^{\mathrm T}&\rule[.5ex]{1.5em}{.4pt}
 \end{pmatrix}.
\]
The amplitude of mode \(n\) is then
\[
 a_n=\boldsymbol l_n^{\mathrm T}\boldsymbol y.
\]
Since \(\boldsymbol P^{-1}\boldsymbol P=\boldsymbol I\), the product of the \(n\)th row of \(\boldsymbol P^{-1}\) and the \(m\)th column of \(\boldsymbol P\) satisfies
\[
 \boldsymbol l_n^{\mathrm T}\boldsymbol r_m=\delta_{nm}
 =\begin{cases}1 & (n=m),\\0 & (n\neq m).\end{cases}
\]
Consequently,
\[
 \begin{aligned}
 \boldsymbol l_n^{\mathrm T}\boldsymbol y
 &=\boldsymbol l_n^{\mathrm T}\sum_{m=1}^{1534}a_m\boldsymbol r_m\\
 &=\sum_{m=1}^{1534}a_m\boldsymbol l_n^{\mathrm T}\boldsymbol r_m\\
 &=\sum_{m=1}^{1534}a_m\delta_{nm}\\
 &=a_n.
 \end{aligned}
\]
The vector \(\boldsymbol l_n^{\mathrm T}\) therefore extracts the amplitude of mode \(n\). This distinction between \(\boldsymbol l_n\) and \(\boldsymbol r_n\) is important because \(\boldsymbol L\) is generally nonsymmetric, and its right eigenvectors need not be orthogonal.

We can also show that each row of \(\boldsymbol P^{-1}\) is a left eigenvector of \(\boldsymbol L\). Multiplying Eq.~\eqref{eq:s-diagonalization} by \(\boldsymbol P^{-1}\) from the left gives
\[
 \begin{aligned}
 \boldsymbol P^{-1}\boldsymbol L
 &=\boldsymbol P^{-1}\boldsymbol P\boldsymbol\Lambda\boldsymbol P^{-1}\\
 &=\boldsymbol\Lambda\boldsymbol P^{-1}.
 \end{aligned}
\]
Taking the \(n\)th row of both sides, we obtain
\begin{equation}
 \boxed{\boldsymbol l_n^{\mathrm T}\boldsymbol L=s_n\boldsymbol l_n^{\mathrm T}.}
 \label{eq:s-left-mode}
\end{equation}

\shead{Contribution of each mode to the state vector}
We now return to Eq.~\eqref{eq:s-state-response} and express the inverse matrix \((i\omega\boldsymbol I-\boldsymbol L)^{-1}\) in terms of the eigenvalues and eigenvectors of \(\boldsymbol L\).

Using Eq.~\eqref{eq:s-diagonalization} and \(\boldsymbol P\boldsymbol P^{-1}=\boldsymbol I\), we obtain
\[
 \begin{aligned}
 i\omega\boldsymbol I-\boldsymbol L
 &=i\omega\boldsymbol I-\boldsymbol P\boldsymbol\Lambda\boldsymbol P^{-1}\\
 &=\boldsymbol P(i\omega\boldsymbol I)\boldsymbol P^{-1}-\boldsymbol P\boldsymbol\Lambda\boldsymbol P^{-1}\\
 &=\boldsymbol P(i\omega\boldsymbol I-\boldsymbol\Lambda)\boldsymbol P^{-1}.
 \end{aligned}
\]
Taking the inverse of both sides gives
\[
 \begin{aligned}
 (i\omega\boldsymbol I-\boldsymbol L)^{-1}
 &=\left[\boldsymbol P(i\omega\boldsymbol I-\boldsymbol\Lambda)\boldsymbol P^{-1}\right]^{-1}\\
 &=\boldsymbol P(i\omega\boldsymbol I-\boldsymbol\Lambda)^{-1}\boldsymbol P^{-1}.
 \end{aligned}
\]
Since \(\boldsymbol\Lambda\) is diagonal [Eq.~\eqref{eq:s-modal-basis}],
\[
 i\omega\boldsymbol I-\boldsymbol\Lambda=
 \begin{pmatrix}
 i\omega-s_1&0&\cdots&0\\
 0&i\omega-s_2&\cdots&0\\
 \vdots&\vdots&\ddots&\vdots\\
 0&0&\cdots&i\omega-s_{1534}
 \end{pmatrix}.
\]
Its inverse is obtained by taking the reciprocal of each diagonal entry,
\[
 (i\omega\boldsymbol I-\boldsymbol\Lambda)^{-1}=
 \begin{pmatrix}
 \dfrac{1}{i\omega-s_1}&0&\cdots&0\\[6pt]
 0&\dfrac{1}{i\omega-s_2}&\cdots&0\\[6pt]
 \vdots&\vdots&\ddots&\vdots\\[4pt]
 0&0&\cdots&\dfrac{1}{i\omega-s_{1534}}
 \end{pmatrix}.
\]
Multiplying this diagonal matrix by \(\boldsymbol P\) from the left gives
\[
 \boldsymbol P(i\omega\boldsymbol I-\boldsymbol\Lambda)^{-1}
 =\begin{pmatrix}
 \dfrac{\boldsymbol r_1}{i\omega-s_1}&\dfrac{\boldsymbol r_2}{i\omega-s_2}&\cdots&
 \dfrac{\boldsymbol r_{1534}}{i\omega-s_{1534}}
 \end{pmatrix}.
\]
Multiplying by \(\boldsymbol P^{-1}\) from the right then gives
\[
 (i\omega\boldsymbol I-\boldsymbol L)^{-1}
 =\frac{\boldsymbol r_1\boldsymbol l_1^{\mathrm T}}{i\omega-s_1}
 +\frac{\boldsymbol r_2\boldsymbol l_2^{\mathrm T}}{i\omega-s_2}
 +\cdots+\frac{\boldsymbol r_{1534}\boldsymbol l_{1534}^{\mathrm T}}{i\omega-s_{1534}}.
\]
We can therefore express the inverse matrix as a sum over all modes,
\begin{equation}
 \boxed{(i\omega\boldsymbol I-\boldsymbol L)^{-1}
 =\sum_{n=1}^{1534}\frac{\boldsymbol r_n\boldsymbol l_n^{\mathrm T}}{i\omega-s_n}.}
 \label{eq:s-resolvent}
\end{equation}

Substituting Eq.~\eqref{eq:s-resolvent} into Eq.~\eqref{eq:s-state-response}, we obtain
\[
 \begin{aligned}
 \hat{\boldsymbol y}
 &=(i\omega\boldsymbol I-\boldsymbol L)^{-1}\boldsymbol b_{xz}\hat{\sigma}\\
 &=\left(\sum_{n=1}^{1534}\frac{\boldsymbol r_n\boldsymbol l_n^{\mathrm T}}{i\omega-s_n}\right)
 \boldsymbol b_{xz}\hat{\sigma}.
 \end{aligned}
\]
The complex amplitude of the state vector is therefore
\begin{equation}
 \boxed{\hat{\boldsymbol y}=\hat{\sigma}\sum_{n=1}^{1534}
 \frac{\boldsymbol r_n\left(\boldsymbol l_n^{\mathrm T}\boldsymbol b_{xz}\right)}{i\omega-s_n}.}
 \label{eq:s-state-modes}
\end{equation}
Each term in Eq.~\eqref{eq:s-state-modes} gives the contribution of one mode to the particle displacements, particle velocities, and cell strains. In particular, \(\boldsymbol l_n^{\mathrm T}\boldsymbol b_{xz}\) determines how strongly the applied shear stress excites mode \(n\).

\shead{Contribution of each mode to the complex compliance}
To calculate the complex compliance, we extract the \(xz\) shear strain from the state vector in Eq.~\eqref{eq:s-state-modes}. From Eqs.~\eqref{eq:s-coordinates} and~\eqref{eq:s-state}, the complex amplitude of the state vector has the form
\[
 \hat{\boldsymbol y}=\begin{pmatrix}\hat{\boldsymbol u}\\\hat{\boldsymbol v}\\\hat{\boldsymbol\epsilon}\end{pmatrix},
 \qquad
 \hat{\boldsymbol\epsilon}=\begin{pmatrix}
 \hat{\gamma}_{xy}\\\hat{\gamma}_{xz}\\\hat{\gamma}_{yz}\\-\widehat{\delta V}/V
 \end{pmatrix}.
\]
As shown in Sec.~S3 A, the complex amplitude of the \(xz\) shear strain is
\[
 \hat{\gamma}_{xz}=\hat{\gamma}e^{-i\delta}.
\]
We denote the corresponding component of the right eigenvector \(\boldsymbol r_n\) by \(r_{n,xz}\). Taking this component of Eq.~\eqref{eq:s-state-modes} gives
\begin{equation}
 \hat{\gamma}e^{-i\delta}=\hat{\sigma}\sum_{n=1}^{1534}
 \frac{r_{n,xz}\left(\boldsymbol l_n^{\mathrm T}\boldsymbol b_{xz}\right)}{i\omega-s_n}.
 \label{eq:s-strain-modes}
\end{equation}

The complex compliance is the ratio of the complex strain amplitude to the stress amplitude [Eq.~\eqref{eq:s-response}]. Dividing both sides of Eq.~\eqref{eq:s-strain-modes} by \(\hat{\sigma}\), we obtain
\[
 \begin{aligned}
 J^*(\omega)&=\frac{\hat{\gamma}e^{-i\delta}}{\hat{\sigma}}\\
 &=\sum_{n=1}^{1534}\frac{r_{n,xz}\left(\boldsymbol l_n^{\mathrm T}\boldsymbol b_{xz}\right)}{i\omega-s_n}.
 \end{aligned}
\]
We can thus express the complex compliance as a sum of contributions from individual modes,
\begin{equation}
 \boxed{J^*(\omega)=\sum_{n=1}^{1534}\frac{R_n}{i\omega-s_n},}
 \label{eq:s-modes}
\end{equation}
where
\begin{equation}
 \boxed{R_n=r_{n,xz}\left(\boldsymbol l_n^{\mathrm T}\boldsymbol b_{xz}\right).}
 \label{eq:s-residue}
\end{equation}

The contribution of mode \(n\) to the complex compliance is determined by two quantities, \(s_n\) and \(R_n\). The eigenvalue \(s_n\) determines how the mode evolves in time. The coefficient \(R_n\) is the product of two factors. The first, \(\boldsymbol l_n^{\mathrm T}\boldsymbol b_{xz}\), describes how strongly the applied shear stress excites the mode. The second, \(r_{n,xz}\), describes how much macroscopic shear strain the mode produces per unit modal amplitude.

If either factor vanishes, the mode makes no contribution to the complex compliance, even when its eigenvalue approaches zero.

Equation~\eqref{eq:s-modes} includes all 1534 modes and is equivalent to Eq.~\eqref{eq:s-response} within the linear response regime. We use Eq.~\eqref{eq:s-modes} to calculate the solid lines in Fig.~\compliancefig{} of the main text. In the next section, we examine how \(s_n\) and \(R_n\) change as the system approaches a mechanical instability and how a single mode comes to dominate the low-frequency viscoelastic response.

\shead{S4. Single-mode dominance and critical scaling}
In Sec.~S3 C, we expressed the complex compliance as a sum of contributions from individual modes [Eq.~\eqref{eq:s-modes}],
\[
 J^*(\omega)=\sum_{n=1}^{1534}\frac{R_n}{i\omega-s_n}.
\]
In this section, we examine why a single mode dominates the low-frequency viscoelastic response near a mechanical instability. We then derive the critical scaling of the relaxation rate and the viscoelastic response from the stress--strain relation near the instability.

\shead{A. Eigenvalues of the time evolution matrix}
To identify the mode responsible for the mechanical instability, we examine how the eigenvalues of the time evolution matrix \(\boldsymbol L\) change with the applied shear stress.

As shown in Sec.~S3 C, the relaxation rate of mode \(n\) is given by \(-\operatorname{Re}s_n\), where \(s_n\) is the corresponding eigenvalue [Eq.~\eqref{eq:s-eigenvectors}]. At each applied stress, we order the eigenvalues by increasing relaxation rate,
\[
 -\operatorname{Re}s_1\leq-\operatorname{Re}s_2\leq\cdots\leq-\operatorname{Re}s_{1534}.
\]
For a complex conjugate pair, we place the eigenvalue with a positive imaginary part first. Since the relaxation rates depend on the applied stress, the order of the modes can change as the stress increases.

We define the critical shear stress \(\sigma_c\) as the stress at which the smallest relaxation rate vanishes. To determine \(\sigma_c\) numerically, we trace the force-balanced states near the instability shown in Fig.~\protocolfig{} of the main text. We control the particle displacement along the direction of the nonaffine response to a small increase in shear stress while keeping the mean pressure and the other two shear stresses constant. The local maximum of the resulting shear stress coincides with the vanishing of the smallest relaxation rate, as shown in Sec.~S4 C.

Figures~\ref{fig:s-spectrum}(a) and~\ref{fig:s-spectrum}(b) show the real and imaginary parts of \(s_1\) and \(s_2\), respectively, as functions of the normalized stress difference
\[
 \frac{\Delta\sigma}{p}=\frac{\sigma_c-\sigma}{p}.
\]
Far from the instability, \(s_1\) and \(s_2\) form a complex conjugate pair and therefore have the same relaxation rate. As the system approaches the instability, the relaxation rate of a mode with a real, negative eigenvalue becomes smaller than that of the complex conjugate pair. This mode then becomes the slowest relaxing mode. The jumps in the imaginary parts in Fig.~\ref{fig:s-spectrum}(b) reflect this change in the order of the relaxation rates.

Sufficiently close to the instability, only \(s_1\) approaches zero, while the relaxation rate of the second mode, \(-\operatorname{Re}s_2\), remains finite [Fig.~\ref{fig:s-spectrum}(a)]. In the following, we focus on this region, where \(s_1\) is real and negative.

As shown in Sec.~S3 C, the first mode then decays exponentially without oscillation at a rate of \(-s_1\). Denoting its relaxation time by \(\tau\), we write
\[
 e^{s_1t}=e^{-t/\tau}.
\]
Comparing the exponents gives
\begin{equation}
 \boxed{\tau=-\frac{1}{s_1}.}
 \label{eq:s-relaxation-time}
\end{equation}
Thus, the relaxation time of the first mode diverges as the system approaches the instability.

To understand the physical meaning of the vanishing relaxation rate, we examine how the particle forces and internal stresses change when the system deforms along the first mode.

In the absence of the oscillatory stress, the state vector of the first mode evolves as
\[
 \boldsymbol y(t)=\boldsymbol r_1e^{s_1t},
\]
where \(\boldsymbol r_1\) is the right eigenvector corresponding to \(s_1\) [Eq.~\eqref{eq:s-eigenvectors}]. From the definitions of the generalized displacement vector and the state vector [Eqs.~\eqref{eq:s-coordinates} and~\eqref{eq:s-state}], we obtain \(\boldsymbol q\) by removing the particle velocity components from \(\boldsymbol y\). Similarly, we define \(\boldsymbol q_1\) by removing the particle velocity components from \(\boldsymbol r_1\). The generalized displacement associated with the first mode is then
\[
 \boldsymbol q(t)=\boldsymbol q_1e^{s_1t}.
\]
Taking the first and second time derivatives gives
\[
 \begin{aligned}
 \dot{\boldsymbol q}(t)&=s_1\boldsymbol q_1e^{s_1t},\\
 \ddot{\boldsymbol q}(t)&=s_1^2\boldsymbol q_1e^{s_1t}.
 \end{aligned}
\]
Since the oscillatory stress is absent, the coupled equations of motion [Eq.~\eqref{eq:s-motion}] reduce to
\[
 \boldsymbol M\ddot{\boldsymbol q}+\boldsymbol D\dot{\boldsymbol q}+\boldsymbol K\boldsymbol q=\boldsymbol 0.
\]
Substituting the expressions for \(\boldsymbol q\), \(\dot{\boldsymbol q}\), and \(\ddot{\boldsymbol q}\) gives
\[
 s_1^2\boldsymbol M\boldsymbol q_1e^{s_1t}
 +s_1\boldsymbol D\boldsymbol q_1e^{s_1t}
 +\boldsymbol K\boldsymbol q_1e^{s_1t}=\boldsymbol 0.
\]
Dividing both sides by \(e^{s_1t}\), we obtain
\begin{equation}
 \left(s_1^2\boldsymbol M+s_1\boldsymbol D+\boldsymbol K\right)\boldsymbol q_1=\boldsymbol 0.
 \label{eq:s-first-mode-motion}
\end{equation}
At the instability, \(s_1=0\). The inertial and damping terms in Eq.~\eqref{eq:s-first-mode-motion} therefore vanish, leaving
\begin{equation}
 \boxed{\boldsymbol K\boldsymbol q_1=\boldsymbol 0.}
 \label{eq:s-zero-stiffness}
\end{equation}

To see how Eq.~\eqref{eq:s-zero-stiffness} affects the particle forces and internal stresses, we consider an infinitesimal static deformation along the first mode,
\[
 \delta\boldsymbol q=a\boldsymbol q_1
 =a\begin{pmatrix}\boldsymbol u_1\\\boldsymbol\epsilon_1\end{pmatrix},
\]
where \(a\) is an infinitesimal amplitude, and \(\boldsymbol u_1\) and \(\boldsymbol\epsilon_1\) are the particle displacement and cell strain components of \(\boldsymbol q_1\), respectively.

From the definitions of the stiffness blocks [Eqs.~\eqref{eq:s-particle-blocks} and~\eqref{eq:s-cell-blocks}], the changes in the particle forces and internal stresses are, to first order,
\[
 \begin{aligned}
 \delta\boldsymbol F&=-\boldsymbol K_{uu}\delta\boldsymbol u-\boldsymbol K_{u\epsilon}\delta\boldsymbol\epsilon,\\
 V\delta\boldsymbol s&=\boldsymbol K_{\epsilon u}\delta\boldsymbol u+\boldsymbol K_{\epsilon\epsilon}\delta\boldsymbol\epsilon.
 \end{aligned}
\]
Using the block form of the stiffness matrix [Eq.~\eqref{eq:s-stiffness}], we can combine these two equations into
\[
 \begin{aligned}
 \begin{pmatrix}-\delta\boldsymbol F\\V\delta\boldsymbol s\end{pmatrix}
 &=\begin{pmatrix}
 \boldsymbol K_{uu}&\boldsymbol K_{u\epsilon}\\
 \boldsymbol K_{\epsilon u}&\boldsymbol K_{\epsilon\epsilon}
 \end{pmatrix}
 \begin{pmatrix}\delta\boldsymbol u\\\delta\boldsymbol\epsilon\end{pmatrix}\\[4pt]
 &=\boldsymbol K\delta\boldsymbol q\\
 &=a\boldsymbol K\boldsymbol q_1.
 \end{aligned}
\]
It follows from Eq.~\eqref{eq:s-zero-stiffness} that
\begin{equation}
 \boxed{\delta\boldsymbol F=\boldsymbol 0,\qquad\delta\boldsymbol s=\boldsymbol 0.}
 \label{eq:s-zero-force-stress}
\end{equation}
Thus, at the instability, an infinitesimal deformation along the first mode produces no change in the net force on each particle or in the four controlled components of the internal stress to first order.

\setcounter{figure}{0}
\renewcommand{\thefigure}{S\arabic{figure}}
\begin{figure}[htbp]
 \centering
 \includegraphics[width=.85\linewidth]{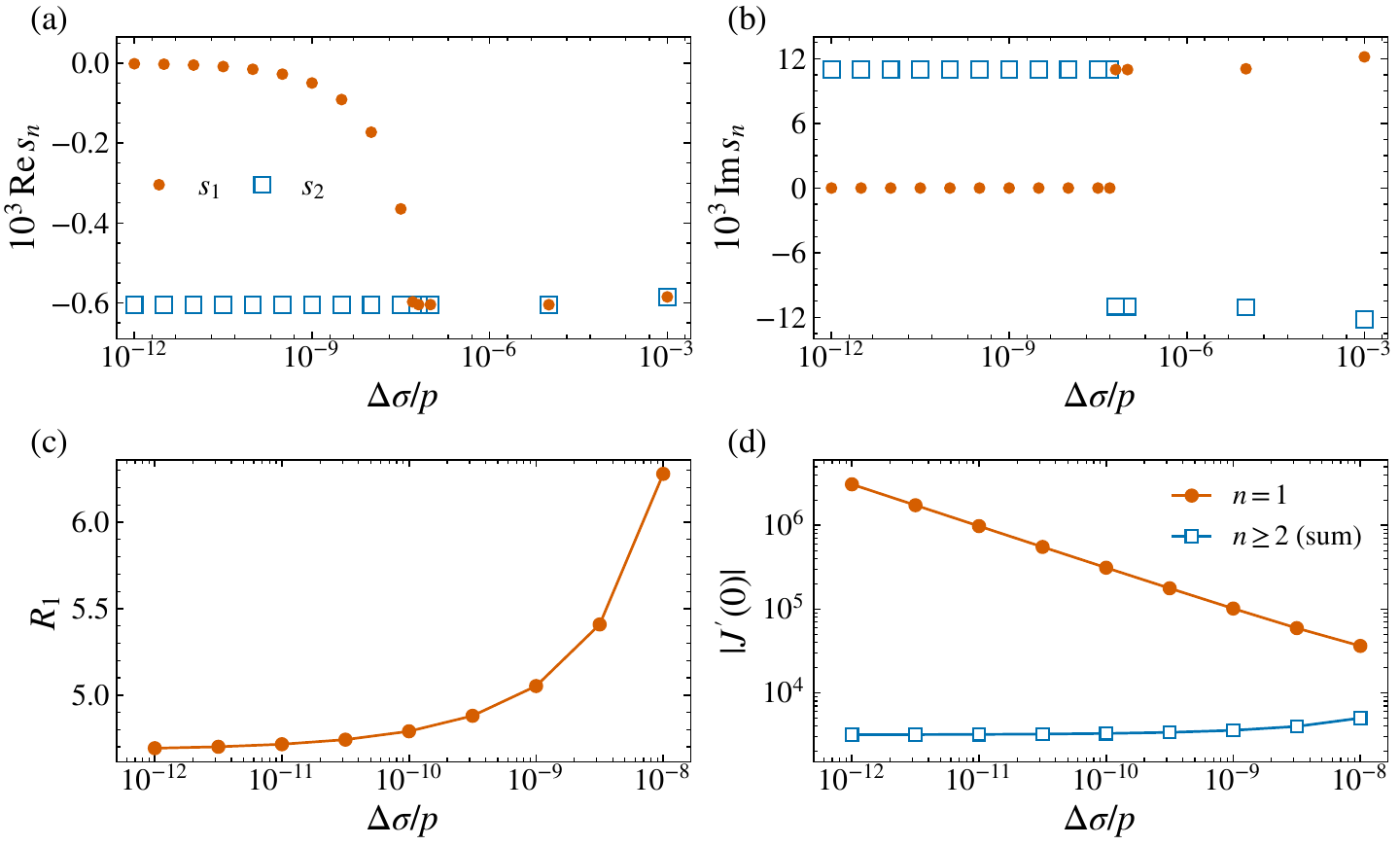}
 \caption{Eigenvalues of the time evolution matrix and static compliance near a mechanical instability. The system consists of the same \(N=256\) Hertzian spheres as in Fig.~\protocolfig{} of the main text. The horizontal axis shows the normalized stress difference \(\Delta\sigma/p\). (a) Real and (b) imaginary parts of the two eigenvalues with the smallest relaxation rates, \(s_1\) (orange circles) and \(s_2\) (blue open squares). For a complex conjugate pair, \(s_1\) denotes the eigenvalue with a positive imaginary part. (c) Coefficient \(R_1\) of the first mode for \(xz\) shear [Eq.~\eqref{eq:s-residue}]. (d) Contribution of the first mode to the static compliance and the absolute value of the sum of the contributions from all remaining modes. The latter sum is negative. Panels (c) and (d) show the results for \(\Delta\sigma/p\leq10^{-8}\). Lines connect the calculated points.}
 \label{fig:s-spectrum}
\end{figure}

\shead{B. Single-mode dominance at low frequencies}
In Sec.~S4 A, we showed that the relaxation rate of the first mode approaches zero as the system approaches the instability. We now examine how this mode comes to dominate the low-frequency viscoelastic response.

We first consider the static compliance. Setting \(\omega=0\) in the modal decomposition of the complex compliance [Eq.~\eqref{eq:s-modes}], we obtain
\[
 \begin{aligned}
 J'(0)&=\sum_{n=1}^{1534}\frac{R_n}{-s_n}\\
 &=-\sum_{n=1}^{1534}\frac{R_n}{s_n}.
 \end{aligned}
\]
Separating the contribution of the first mode from those of the remaining modes gives
\begin{equation}
 J'(0)=-\frac{R_1}{s_1}-\sum_{n=2}^{1534}\frac{R_n}{s_n}.
 \label{eq:s-static-split}
\end{equation}

The first term on the right-hand side of Eq.~\eqref{eq:s-static-split} depends on both the eigenvalue \(s_1\) and the coefficient \(R_1\) defined in Eq.~\eqref{eq:s-residue}. As the system approaches the instability, \(s_1\) approaches zero from below [Fig.~\ref{fig:s-spectrum}(a)], while \(R_1\) approaches a finite positive value [Fig.~\ref{fig:s-spectrum}(c)]. The contribution of the first mode therefore diverges.

Figure~\ref{fig:s-spectrum}(d) compares the magnitudes of the two terms on the right-hand side of Eq.~\eqref{eq:s-static-split}. While the contribution of the first mode diverges, the sum of the contributions from the remaining modes stays finite. Thus, sufficiently close to the instability, the static compliance is dominated by the first mode. Using the relaxation time \(\tau=-1/s_1\) [Eq.~\eqref{eq:s-relaxation-time}], we obtain
\[
 J'(0)\simeq-\frac{R_1}{s_1}=R_1\tau.
\]

We next consider the response at finite angular frequencies. As in Eq.~\eqref{eq:s-static-split}, we separate the contribution of the first mode in Eq.~\eqref{eq:s-modes},
\[
 J^*(\omega)=\frac{R_1}{i\omega-s_1}+\sum_{n=2}^{1534}\frac{R_n}{i\omega-s_n}.
\]
Substituting \(s_1=-1/\tau\) into the first term gives
\[
 \begin{aligned}
 \frac{R_1}{i\omega-s_1}&=\frac{R_1}{i\omega+1/\tau}\\
 &=\frac{R_1\tau}{1+i\omega\tau}.
 \end{aligned}
\]
The complex compliance can therefore be written as
\begin{equation}
 J^*(\omega)=\frac{R_1\tau}{1+i\omega\tau}+\sum_{n=2}^{1534}\frac{R_n}{i\omega-s_n}.
 \label{eq:s-dynamic-split}
\end{equation}

In the low-frequency regime \(\omega\tau\lesssim1\), the denominator of the first term in Eq.~\eqref{eq:s-dynamic-split} remains of order unity. Since \(R_1\) approaches a finite positive value, this term grows in proportion to \(\tau\) at fixed \(\omega\tau\). If the sum of the contributions from the remaining modes stays finite in this frequency range, the first mode dominates the complex compliance sufficiently close to the instability.

We can then approximate Eq.~\eqref{eq:s-dynamic-split} by
\begin{equation}
 \boxed{J^*(\omega)\simeq\frac{R_1}{i\omega-s_1}=\frac{R_1\tau}{1+i\omega\tau}.}
 \label{eq:s-slow}
\end{equation}

Equation~\eqref{eq:s-slow} describes the low-frequency viscoelastic response in terms of the relaxation time \(\tau\) and the coefficient \(R_1\) of the first mode. As shown in Fig.~\compliancefig{} of the main text, this single-mode approximation (black dashed lines) reproduces the low-frequency behavior of the storage compliance, loss compliance, and loss tangent at \(\Delta\sigma/p=10^{-11}\).

In the next section, we derive how the relaxation rate \(-s_1\) depends on the stress difference \(\Delta\sigma\).

\shead{C. Critical scaling of the relaxation rate}
In Sec.~S4 B, we showed that the low-frequency viscoelastic response is governed by the relaxation rate \(-s_1\) and the coefficient \(R_1\) of the first mode. Since \(R_1\) approaches a finite positive value near the instability [Fig.~\ref{fig:s-spectrum}(c)], the critical behavior of the viscoelastic response is determined by how \(-s_1\) approaches zero. We derive this dependence from the static stress--strain relation.

\shead{Relation between the relaxation rate and the slope of the stress--strain curve}
We first show that the slope of the stress--strain curve vanishes when the relaxation rate of the first mode vanishes.

Consider two neighboring force-balanced states at the same mean pressure and the same \(xy\) and \(yz\) shear stresses. Let \(\mathrm d\sigma\) be the difference in the \(xz\) shear stress between these states and \(\mathrm d\boldsymbol y\) the corresponding change in the state vector.

In Sec.~S3 B, we derived the first-order equations of motion [Eq.~\eqref{eq:s-first}],
\[
 \dot{\boldsymbol y}=\boldsymbol L\boldsymbol y+\boldsymbol b_{xz}\delta\sigma_{xz}(t).
\]
Since the particles and the cell are at rest in both states, the time derivative of the state vector vanishes. Taking one state as the reference and setting \(\delta\sigma_{xz}=\mathrm d\sigma\), we obtain, to first order,
\begin{equation}
 \boldsymbol L\,\mathrm d\boldsymbol y+\boldsymbol b_{xz}\,\mathrm d\sigma=\boldsymbol 0.
 \label{eq:s-static-tangent}
\end{equation}

To determine how each mode contributes to the change in the state vector, we multiply both sides of Eq.~\eqref{eq:s-static-tangent} by the left eigenvector \(\boldsymbol l_n^{\mathrm T}\),
\[
 \boldsymbol l_n^{\mathrm T}\boldsymbol L\,\mathrm d\boldsymbol y
 +\boldsymbol l_n^{\mathrm T}\boldsymbol b_{xz}\,\mathrm d\sigma=0.
\]
Using the left eigenvalue equation [Eq.~\eqref{eq:s-left-mode}],
\[
 \boldsymbol l_n^{\mathrm T}\boldsymbol L=s_n\boldsymbol l_n^{\mathrm T},
\]
we obtain
\begin{equation}
 s_n\boldsymbol l_n^{\mathrm T}\mathrm d\boldsymbol y
 +\left(\boldsymbol l_n^{\mathrm T}\boldsymbol b_{xz}\right)\mathrm d\sigma=0.
 \label{eq:s-tangent-modes}
\end{equation}
This equation holds for each mode.

At the instability, \(s_1=0\). For the first mode, Eq.~\eqref{eq:s-tangent-modes} therefore reduces to
\begin{equation}
 \left(\boldsymbol l_1^{\mathrm T}\boldsymbol b_{xz}\right)\mathrm d\sigma=0.
 \label{eq:s-tangent-zero}
\end{equation}
From Eq.~\eqref{eq:s-residue}, the coefficient of the first mode is
\[
 R_1=r_{1,xz}\left(\boldsymbol l_1^{\mathrm T}\boldsymbol b_{xz}\right).
\]
Since \(R_1\) approaches a finite positive value [Fig.~\ref{fig:s-spectrum}(c)], both factors are nonzero. In particular, \(\boldsymbol l_1^{\mathrm T}\boldsymbol b_{xz}\neq0\). Equation~\eqref{eq:s-tangent-zero} therefore gives
\[
 \mathrm d\sigma=0.
\]

We next examine how the state vector changes under this condition. Substituting \(\mathrm d\sigma=0\) into Eq.~\eqref{eq:s-tangent-modes} gives
\[
 s_n\boldsymbol l_n^{\mathrm T}\mathrm d\boldsymbol y=0.
\]
Since all eigenvalues except \(s_1\) remain nonzero at the instability [Sec.~S4 A], we obtain
\begin{equation}
 \boldsymbol l_n^{\mathrm T}\mathrm d\boldsymbol y=0\qquad(n\neq1).
 \label{eq:s-tangent-others}
\end{equation}

As shown in Sec.~S3 C, \(\boldsymbol l_n^{\mathrm T}\mathrm d\boldsymbol y\) gives the amplitude of mode \(n\) in \(\mathrm d\boldsymbol y\). Expanding \(\mathrm d\boldsymbol y\) in the right eigenvectors and using Eq.~\eqref{eq:s-tangent-others}, we obtain
\begin{equation}
 \begin{aligned}
 \mathrm d\boldsymbol y
 &=\sum_{n=1}^{1534}\boldsymbol r_n\left(\boldsymbol l_n^{\mathrm T}\mathrm d\boldsymbol y\right)\\
 &=\boldsymbol r_1\left(\boldsymbol l_1^{\mathrm T}\mathrm d\boldsymbol y\right).
 \end{aligned}
 \label{eq:s-tangent-direction}
\end{equation}
Thus, at the instability, the change in the state vector occurs entirely along the first mode.

Taking the \(xz\) shear strain component of Eq.~\eqref{eq:s-tangent-direction} gives
\[
 \mathrm d\gamma_{xz}=r_{1,xz}\left(\boldsymbol l_1^{\mathrm T}\mathrm d\boldsymbol y\right).
\]
Since \(r_{1,xz}\neq0\), a nonzero displacement along the first mode changes the shear strain. At the instability, the shear strain therefore changes while the shear stress remains unchanged to first order. Denoting the shear strain at the instability by \(\gamma_c\), we obtain
\begin{equation}
 \boxed{\left.\frac{\mathrm d\sigma}{\mathrm d\gamma_{xz}}\right|_{\gamma_c}=0.}
 \label{eq:s-zero-slope}
\end{equation}

\shead{Stress--strain relation near the instability}
We now use Eq.~\eqref{eq:s-zero-slope} to determine how the shear stress depends on the shear strain near the instability. Expanding \(\sigma\) about \(\gamma_c\) gives
\begin{equation}
 \begin{aligned}
 \sigma={}&\sigma_c+\left.\frac{\mathrm d\sigma}{\mathrm d\gamma_{xz}}\right|_{\gamma_c}(\gamma_{xz}-\gamma_c)\\
 &+\frac{1}{2}\left.\frac{\mathrm d^2\sigma}{\mathrm d\gamma_{xz}^2}\right|_{\gamma_c}(\gamma_{xz}-\gamma_c)^2+\cdots.
 \end{aligned}
 \label{eq:s-stress-expansion}
\end{equation}
The linear term vanishes by Eq.~\eqref{eq:s-zero-slope}. We assume that the stress--strain relation is twice continuously differentiable near the instability and that the second derivative at \(\gamma_c\) is finite and negative. Under these conditions, the shear stress has a local maximum at \(\gamma_c\), as described in Sec.~S4 A.

Keeping the leading term in Eq.~\eqref{eq:s-stress-expansion}, we obtain
\[
 \sigma-\sigma_c\simeq\frac{1}{2}
 \left.\frac{\mathrm d^2\sigma}{\mathrm d\gamma_{xz}^2}\right|_{\gamma_c}(\gamma_{xz}-\gamma_c)^2.
\]
Since the second derivative is negative, the stress difference from the instability satisfies
\begin{equation}
 \boxed{\Delta\sigma=\sigma_c-\sigma\propto(\gamma_c-\gamma_{xz})^2.}
 \label{eq:s-gap-quadratic}
\end{equation}

For the instability shown in Fig.~\protocolfig(c) of the main text, we numerically find
\[
 \Delta\sigma\propto(\gamma_c-\gamma_{xz})^{1.998},
\]
consistent with the quadratic dependence in Eq.~\eqref{eq:s-gap-quadratic}. Taking the square root of Eq.~\eqref{eq:s-gap-quadratic} on the stable branch, we obtain
\begin{equation}
 \boxed{\gamma_c-\gamma_{xz}\propto(\Delta\sigma)^{1/2}.}
 \label{eq:s-strain-gap}
\end{equation}

\shead{Critical scaling of the relaxation rate}
We next use the stress--strain relation to determine the static compliance. At fixed mean pressure and fixed \(xy\) and \(yz\) shear stresses, the static compliance is
\[
 J'(0)=\frac{\mathrm d\gamma_{xz}}{\mathrm d\sigma},
\]
where \(\mathrm d\gamma_{xz}\) is the infinitesimal shear strain measured relative to the periodic cell at each force-balanced state [Eq.~\eqref{eq:s-coordinates}]. Figure~\protocolfig(c) uses the initial cell as the reference. Near this instability, the ratio of the strain increments in the two conventions approaches a finite, nonzero value, so both give the same scaling exponent.

Expanding the slope of the stress--strain curve about \(\gamma_c\) gives
\[
 \begin{aligned}
 \frac{\mathrm d\sigma}{\mathrm d\gamma_{xz}}
 ={}&\left.\frac{\mathrm d\sigma}{\mathrm d\gamma_{xz}}\right|_{\gamma_c}\\
 &+\left.\frac{\mathrm d^2\sigma}{\mathrm d\gamma_{xz}^2}\right|_{\gamma_c}(\gamma_{xz}-\gamma_c)+\cdots.
 \end{aligned}
\]
Using Eq.~\eqref{eq:s-zero-slope} and keeping the leading term, we obtain
\[
 \frac{\mathrm d\sigma}{\mathrm d\gamma_{xz}}\propto\gamma_c-\gamma_{xz}.
\]
Substituting Eq.~\eqref{eq:s-strain-gap} gives
\[
 \frac{\mathrm d\sigma}{\mathrm d\gamma_{xz}}\propto(\Delta\sigma)^{1/2}.
\]
The static compliance is the reciprocal of this slope. Thus,
\[
 \begin{aligned}
 J'(0)&=\frac{\mathrm d\gamma_{xz}}{\mathrm d\sigma}\\
 &=\left(\frac{\mathrm d\sigma}{\mathrm d\gamma_{xz}}\right)^{-1},
 \end{aligned}
\]
and hence
\begin{equation}
 \boxed{J'(0)\propto(\Delta\sigma)^{-1/2}.}
 \label{eq:s-static-divergence}
\end{equation}

We can also express the static compliance in terms of the relaxation rate of the first mode. Setting \(\omega=0\) in the single-mode approximation [Eq.~\eqref{eq:s-slow}] gives
\begin{equation}
 J'(0)\simeq-\frac{R_1}{s_1}.
 \label{eq:s-static-slow}
\end{equation}
Solving Eq.~\eqref{eq:s-static-slow} for the relaxation rate, we obtain
\[
 -s_1\simeq\frac{R_1}{J'(0)}.
\]
Since \(R_1\) approaches a finite positive value [Fig.~\ref{fig:s-spectrum}(c)], the relaxation rate scales as the inverse of the static compliance,
\[
 -s_1\propto\frac{1}{J'(0)}.
\]
Substituting Eq.~\eqref{eq:s-static-divergence}, we obtain
\begin{equation}
 \boxed{-s_1\propto(\Delta\sigma)^{1/2}.}
 \label{eq:s-rate-scaling}
\end{equation}
This scaling is consistent with the numerical results shown in the inset of Fig.~\protocolfig(d) of the main text.

Finally, using the definition of the relaxation time [Eq.~\eqref{eq:s-relaxation-time}], we obtain
\[
 \boxed{\tau=-\frac{1}{s_1}\propto(\Delta\sigma)^{-1/2}.}
\]

\shead{D. Critical scaling of the viscoelastic response}
In Sec.~S4 C, we showed that the relaxation time diverges as \(\tau\propto(\Delta\sigma)^{-1/2}\) [Eqs.~\eqref{eq:s-relaxation-time} and~\eqref{eq:s-rate-scaling}]. We now use this result to derive the dependence of the viscoelastic response on the angular frequency \(\omega\) and the stress difference \(\Delta\sigma\).

\shead{Storage compliance, loss compliance, and loss tangent}
In the single-mode approximation [Eq.~\eqref{eq:s-slow}], the complex compliance is
\[
 J^*(\omega)\simeq\frac{R_1\tau}{1+i\omega\tau}.
\]
To separate the real and imaginary parts, we multiply the numerator and denominator by \(1-i\omega\tau\),
\begin{equation}
 \begin{aligned}
 J^*(\omega)
 &\simeq\frac{R_1\tau(1-i\omega\tau)}{(1+i\omega\tau)(1-i\omega\tau)}\\
 &=\frac{R_1\tau(1-i\omega\tau)}{1+(\omega\tau)^2}\\
 &=\frac{R_1\tau}{1+(\omega\tau)^2}-i\frac{R_1\omega\tau^2}{1+(\omega\tau)^2}.
 \end{aligned}
 \label{eq:s-slow-rational}
\end{equation}
Comparing Eq.~\eqref{eq:s-slow-rational} with the definition of the complex compliance, \(J^*=J'-iJ''\) [Eq.~\eqref{eq:s-sign}], we obtain the storage and loss compliances,
\begin{equation}
 J'(\omega)\simeq\frac{R_1\tau}{1+(\omega\tau)^2},
 \label{eq:s-slow-storage}
\end{equation}
\begin{equation}
 J''(\omega)\simeq\frac{R_1\omega\tau^2}{1+(\omega\tau)^2}.
 \label{eq:s-slow-loss}
\end{equation}
Taking the ratio of Eqs.~\eqref{eq:s-slow-loss} and~\eqref{eq:s-slow-storage} gives the loss tangent,
\begin{equation}
 \tan\delta(\omega)=\frac{J''(\omega)}{J'(\omega)}\simeq\omega\tau.
 \label{eq:s-slow-tan}
\end{equation}

\shead{Critical scaling of the loss peak}
As shown in Fig.~\compliancefig(b) of the main text, the low-frequency loss peak grows and shifts to lower frequencies as the system approaches the instability. To determine the frequency of this peak, we differentiate Eq.~\eqref{eq:s-slow-loss} with respect to \(\omega\),
\[
 \begin{aligned}
 \frac{\mathrm dJ''}{\mathrm d\omega}
 &\simeq R_1\tau^2\frac{1+(\omega\tau)^2-2(\omega\tau)^2}{[1+(\omega\tau)^2]^2}\\
 &=R_1\tau^2\frac{1-(\omega\tau)^2}{[1+(\omega\tau)^2]^2}.
 \end{aligned}
\]
The derivative changes from positive to negative at \(\omega\tau=1\). The peak frequency is therefore
\[
 \omega_{\mathrm{peak}}\simeq\frac{1}{\tau}.
\]
Substituting this frequency into Eq.~\eqref{eq:s-slow-loss} gives the height of the loss peak,
\[
 \begin{aligned}
 J''_{\max}&=J''(\omega_{\mathrm{peak}})\\
 &\simeq\frac{R_1(1/\tau)\tau^2}{1+(1/\tau)^2\tau^2}\\
 &=\frac{R_1\tau}{2}.
 \end{aligned}
\]
Thus, both the static compliance \(J'(0)\simeq R_1\tau\) [Eq.~\eqref{eq:s-static-slow}] and the loss peak height are proportional to the relaxation time, while the peak frequency is inversely proportional to it.

Since \(R_1\) approaches a finite positive value [Fig.~\ref{fig:s-spectrum}(c)] and \(\tau\propto(\Delta\sigma)^{-1/2}\) [Sec.~S4 C], we obtain the critical scaling relations
\begin{equation}
 \boxed{\begin{aligned}
 J'(0)&\simeq R_1\tau\propto(\Delta\sigma)^{-1/2},\\
 J''_{\max}&\simeq\frac{R_1\tau}{2}\propto(\Delta\sigma)^{-1/2},\\
 \omega_{\mathrm{peak}}&\simeq\frac{1}{\tau}\propto(\Delta\sigma)^{1/2}.
 \end{aligned}}
 \label{eq:s-peak-scaling}
\end{equation}

\shead{Scaling of the frequency-dependent response}
We next examine how the frequency-dependent response scales with \(\Delta\sigma\). Dividing Eqs.~\eqref{eq:s-slow-storage} and~\eqref{eq:s-slow-loss} by \(R_1\tau\) gives
\[
 \begin{aligned}
 \frac{J'(\omega)}{R_1\tau}&\simeq\frac{1}{1+(\omega\tau)^2},\\[4pt]
 \frac{J''(\omega)}{R_1\tau}&\simeq\frac{\omega\tau}{1+(\omega\tau)^2}.
 \end{aligned}
\]
Both scaled compliances and the loss tangent [Eq.~\eqref{eq:s-slow-tan}] depend only on the product \(\omega\tau\). From Eq.~\eqref{eq:s-peak-scaling}, the vertical and horizontal scaling factors are
\[
 \frac{1}{R_1\tau}\propto(\Delta\sigma)^{1/2},
\]
and
\[
 \omega\tau\propto\frac{\omega}{(\Delta\sigma)^{1/2}},
\]
respectively. We can therefore express the viscoelastic response in the following scaling form,
\begin{equation}
 \boxed{\begin{aligned}
 J'(\omega,\Delta\sigma)&\simeq(\Delta\sigma)^{-1/2}
 f'\left(\frac{\omega}{(\Delta\sigma)^{1/2}}\right),\\[4pt]
 J''(\omega,\Delta\sigma)&\simeq(\Delta\sigma)^{-1/2}
 f''\left(\frac{\omega}{(\Delta\sigma)^{1/2}}\right),\\[4pt]
 \tan\delta(\omega,\Delta\sigma)&\simeq
 f_\delta\left(\frac{\omega}{(\Delta\sigma)^{1/2}}\right),
 \end{aligned}}
 \label{eq:s-response-scaling}
\end{equation}
where \(f'\), \(f''\), and \(f_\delta\) are scaling functions independent of \(\Delta\sigma\).

Equation~\eqref{eq:s-response-scaling} predicts that the low-frequency data at different stresses collapse onto a single curve in each panel of Fig.~\scalingfig{} when \(J'(\Delta\sigma)^{1/2}\), \(J''(\Delta\sigma)^{1/2}\), and \(\tan\delta\) are plotted against \(\omega/(\Delta\sigma)^{1/2}\). This prediction is consistent with the numerical results in Fig.~\scalingfig.

\shead{Low-frequency limit}
In the low-frequency limit \(\omega\tau\ll1\), the denominator in Eqs.~\eqref{eq:s-slow-storage} and~\eqref{eq:s-slow-loss} reduces to
\[
 1+(\omega\tau)^2\simeq1.
\]
Equations~\eqref{eq:s-slow-storage}--\eqref{eq:s-slow-tan} then give
\[
 \begin{aligned}
 J'(\omega)&\simeq R_1\tau,\\
 J''(\omega)&\simeq R_1\omega\tau^2,\\
 \tan\delta(\omega)&\simeq\omega\tau.
 \end{aligned}
\]
Substituting \(\tau\propto(\Delta\sigma)^{-1/2}\), we obtain
\begin{equation}
 \boxed{\begin{aligned}
 J'(\omega)&\propto(\Delta\sigma)^{-1/2},\\
 J''(\omega)&\propto\omega(\Delta\sigma)^{-1},\\
 \tan\delta(\omega)&\propto\omega(\Delta\sigma)^{-1/2}.
 \end{aligned}}
 \label{eq:s-low-frequency-scaling}
\end{equation}
At a fixed stress, \(J'\) approaches a constant as \(\omega\to0\), while both \(J''\) and \(\tan\delta\) are proportional to \(\omega\), consistent with Fig.~\scalingfig. At a fixed angular frequency within the regime \(\omega\tau\ll1\), the loss compliance increases as \((\Delta\sigma)^{-1}\), more rapidly than the storage compliance and the loss tangent, both of which increase as \((\Delta\sigma)^{-1/2}\).

\shead{S5. Viscoelastic response to different deformations}
The critical viscoelastic response near a mechanical instability also appears for deformations other than shear in the direction of static loading. As shown in Fig.~\directionsfig{} of the main text, the loss compliances for \(xy\), \(yz\), and \(xz\) shear and volumetric compression exhibit low-frequency peaks of different heights. However, their peak frequencies converge to a common value as the system approaches the instability. In this section, we show how these features arise from the same relaxation mode.

\shead{A. Modal decomposition for different deformations}
In Sec.~S3, we calculated the complex compliance for an oscillatory shear stress applied in the \(xz\) direction. We now consider the response of the same reference state to four types of deformation, denoted by \(\alpha=xy,yz,xz,\mathrm{vol}\). For shear, we use the shear stress and shear strain in the corresponding direction. For volumetric compression, we use the change in mean pressure \(\delta p\) and the compressive strain \(-\delta V/V\). In each case, all other external stress components are held fixed.

\shead{Equations of motion for different deformations}
We first examine how the equations of motion change with the type of deformation. In Eq.~\eqref{eq:s-stress-increment}, we applied an oscillatory stress only in the \(xz\) direction. To generalize this equation, we introduce a unit vector \(\boldsymbol c_\alpha\) that selects the corresponding component of the stress vector defined in Eq.~\eqref{eq:s-stress-vector}. For example,
\[
 \boldsymbol c_{xz}=\begin{pmatrix}0\\1\\0\\0\end{pmatrix},
 \qquad
 \boldsymbol c_{\mathrm{vol}}=\begin{pmatrix}0\\0\\0\\1\end{pmatrix}.
\]
The change in the external stress is then
\[
 \delta\boldsymbol s_{\mathrm{ext}}(t)=\boldsymbol c_\alpha\,\delta\sigma_\alpha(t),
\]
where \(\delta\sigma_{\mathrm{vol}}(t)=\delta p(t)\).

The external stress enters the linearized stress conditions for the cell [Eq.~\eqref{eq:s-cell-linear}] through the term
\[
 V\delta\boldsymbol s_{\mathrm{ext}}(t)=V\boldsymbol c_\alpha\,\delta\sigma_\alpha(t).
\]
Thus, the equations of motion for the state vector \(\boldsymbol y\) [Eq.~\eqref{eq:s-blocks}] become
\[
 \boldsymbol A\dot{\boldsymbol y}=\boldsymbol B\boldsymbol y+\boldsymbol f_\alpha\,\delta\sigma_\alpha(t),
\]
where
\[
 \boldsymbol f_\alpha=V\begin{pmatrix}\boldsymbol 0\\\boldsymbol 0\\\boldsymbol c_\alpha\end{pmatrix}.
\]
Multiplying both sides by \(\boldsymbol A^{-1}\), we obtain
\[
 \dot{\boldsymbol y}=\boldsymbol A^{-1}\boldsymbol B\boldsymbol y
 +\boldsymbol A^{-1}\boldsymbol f_\alpha\,\delta\sigma_\alpha(t).
\]
Using \(\boldsymbol L=\boldsymbol A^{-1}\boldsymbol B\) as in Eq.~\eqref{eq:s-first} and defining \(\boldsymbol b_\alpha=\boldsymbol A^{-1}\boldsymbol f_\alpha\), we obtain
\begin{equation}
 \boxed{\dot{\boldsymbol y}=\boldsymbol L\boldsymbol y+\boldsymbol b_\alpha\,\delta\sigma_\alpha(t).}
 \label{eq:s-probe-motion}
\end{equation}
Since we linearize the equations of motion about the same reference state, the matrices \(\boldsymbol A\) and \(\boldsymbol B\) are common to all four deformations. Consequently, the time evolution matrix \(\boldsymbol L\) is also common to all four deformations. Only the vector \(\boldsymbol b_\alpha\), which describes how the applied stress drives the system, depends on the type of deformation.

\shead{Modal decomposition of the complex compliance}
We next calculate the complex compliance for each deformation. As in Sec.~S3 C, we first determine the steady-state response of the state vector and then extract the strain component corresponding to the applied stress.

Following Eq.~\eqref{eq:s-ansatz}, we write the oscillatory stress and the steady-state response as
\[
 \begin{aligned}
 \delta\sigma_\alpha(t)&=\operatorname{Im}\left[\hat{\sigma}_\alpha e^{i\omega t}\right],\\
 \boldsymbol y(t)&=\operatorname{Im}\left[\hat{\boldsymbol y}e^{i\omega t}\right].
 \end{aligned}
\]
Substituting these expressions into Eq.~\eqref{eq:s-probe-motion} and equating the complex amplitudes on both sides, we obtain
\[
 i\omega\hat{\boldsymbol y}=\boldsymbol L\hat{\boldsymbol y}+\boldsymbol b_\alpha\hat{\sigma}_\alpha.
\]
Rearranging gives
\[
 (i\omega\boldsymbol I-\boldsymbol L)\hat{\boldsymbol y}=\boldsymbol b_\alpha\hat{\sigma}_\alpha.
\]
Hence, as in Eq.~\eqref{eq:s-state-response}, the complex amplitude of the state vector is
\[
 \hat{\boldsymbol y}=(i\omega\boldsymbol I-\boldsymbol L)^{-1}\boldsymbol b_\alpha\hat{\sigma}_\alpha.
\]
Since \(\boldsymbol L\) is common to all four deformations, we can use the same eigenvalues \(s_n\) and right and left eigenvectors \(\boldsymbol r_n\) and \(\boldsymbol l_n\) to expand the inverse matrix. Using Eq.~\eqref{eq:s-resolvent}, we obtain
\[
 \begin{aligned}
 \hat{\boldsymbol y}
 &=\left(\sum_{n=1}^{1534}\frac{\boldsymbol r_n\boldsymbol l_n^{\mathrm T}}{i\omega-s_n}\right)
 \boldsymbol b_\alpha\hat{\sigma}_\alpha\\
 &=\hat{\sigma}_\alpha\sum_{n=1}^{1534}
 \frac{\boldsymbol r_n\left(\boldsymbol l_n^{\mathrm T}\boldsymbol b_\alpha\right)}{i\omega-s_n}.
 \end{aligned}
\]

To obtain the complex compliance, we extract the strain corresponding to the applied stress. From Eqs.~\eqref{eq:s-coordinates} and~\eqref{eq:s-state}, the strain components of the state vector are
\[
 \hat{\boldsymbol\epsilon}=\begin{pmatrix}
 \hat{\gamma}_{xy}\\\hat{\gamma}_{xz}\\\hat{\gamma}_{yz}\\-\widehat{\delta V}/V
 \end{pmatrix}.
\]
The complex amplitude of the strain for deformation \(\alpha\) is therefore
\[
 \hat{\epsilon}_\alpha=\boldsymbol c_\alpha^{\mathrm T}\hat{\boldsymbol\epsilon}.
\]
Denoting the corresponding component of the right eigenvector \(\boldsymbol r_n\) by \(r_{n,\alpha}\), we obtain
\[
 \hat{\epsilon}_\alpha=\hat{\sigma}_\alpha\sum_{n=1}^{1534}
 \frac{r_{n,\alpha}\left(\boldsymbol l_n^{\mathrm T}\boldsymbol b_\alpha\right)}{i\omega-s_n}.
\]
Dividing by the applied stress amplitude, as in Eq.~\eqref{eq:s-response}, gives the complex compliance,
\begin{equation}
 \boxed{J_\alpha^*(\omega)=\frac{\hat{\epsilon}_\alpha}{\hat{\sigma}_\alpha}
 =\sum_{n=1}^{1534}\frac{R_{n,\alpha}}{i\omega-s_n},}
 \label{eq:s-probe-modes}
\end{equation}
where
\begin{equation}
 \boxed{R_{n,\alpha}=r_{n,\alpha}\left(\boldsymbol l_n^{\mathrm T}\boldsymbol b_\alpha\right).}
 \label{eq:s-probe-residue}
\end{equation}

Equation~\eqref{eq:s-probe-modes} shows that the eigenvalues \(s_n\) are common to all four deformations, whereas the coupling coefficients \(R_{n,\alpha}\) depend on the type of deformation. As in Eq.~\eqref{eq:s-residue}, each coupling coefficient is the product of two factors. The factor \(\boldsymbol l_n^{\mathrm T}\boldsymbol b_\alpha\) determines how strongly the applied stress excites mode \(n\), and \(r_{n,\alpha}\) determines how much strain in the measured component this mode produces per unit modal amplitude.

\shead{B. Common relaxation time and critical scaling}
As shown in Sec.~S4 B, only \(s_1\) approaches zero as the system approaches the mechanical instability. If \(R_{1,\alpha}\) approaches a finite nonzero value and the contribution of the remaining modes stays finite, the first mode dominates the low-frequency response. Following the same argument as in Eqs.~\eqref{eq:s-dynamic-split} and~\eqref{eq:s-slow}, we obtain from Eq.~\eqref{eq:s-probe-modes}
\begin{equation}
 \boxed{J_\alpha^*(\omega)\simeq\frac{R_{1,\alpha}}{i\omega-s_1}.}
 \label{eq:s-probe-slow}
\end{equation}
Since \(s_1\) is common to all four deformations, they share the same relaxation time \(\tau=-1/s_1\) [Eq.~\eqref{eq:s-relaxation-time}]. The results derived in Sec.~S4 D therefore apply to each deformation simply by replacing \(R_1\) with \(R_{1,\alpha}\).

From Eqs.~\eqref{eq:s-slow-rational}--\eqref{eq:s-slow-loss}, the storage and loss compliances are
\begin{equation}
 J'_\alpha(\omega)\simeq\frac{-R_{1,\alpha}s_1}{s_1^2+\omega^2},
 \label{eq:s-probe-storage}
\end{equation}
\begin{equation}
 J''_\alpha(\omega)\simeq\frac{R_{1,\alpha}\omega}{s_1^2+\omega^2}.
 \label{eq:s-probe-loss}
\end{equation}
For \(R_{1,\alpha}>0\), the loss compliance reaches its maximum at \(\omega=1/\tau=-s_1\), as shown in Sec.~S4 D. The peak height and peak frequency are therefore
\begin{equation}
 J''_{\max,\alpha}\simeq-\frac{R_{1,\alpha}}{2s_1},
 \label{eq:s-probe-height}
\end{equation}
\begin{equation}
 \boxed{\omega_{\mathrm{peak},\alpha}\simeq-s_1.}
 \label{eq:s-probe-frequency}
\end{equation}
The peak height depends on the coupling coefficient \(R_{1,\alpha}\), whereas the peak frequency is determined solely by the relaxation rate \(-s_1\). This explains why the loss peaks for different deformations have different heights but converge to the same frequency near the instability, as shown in Fig.~\directionsfig{} of the main text.

We next examine how these quantities depend on the stress difference \(\Delta\sigma=\sigma_c-\sigma\). From Eq.~\eqref{eq:s-rate-scaling}, the relaxation rate scales as
\[
 -s_1\propto(\Delta\sigma)^{1/2}.
\]
Substituting this relation into Eqs.~\eqref{eq:s-probe-storage}, \eqref{eq:s-probe-height}, and~\eqref{eq:s-probe-frequency}, we obtain
\begin{equation}
 \boxed{\begin{aligned}
 J'_\alpha(0)&\propto(\Delta\sigma)^{-1/2},\\
 J''_{\max,\alpha}&\propto(\Delta\sigma)^{-1/2},\\
 \omega_{\mathrm{peak},\alpha}&\propto(\Delta\sigma)^{1/2}.
 \end{aligned}}
 \label{eq:s-probe-scaling}
\end{equation}
Thus, all deformations for which \(R_{1,\alpha}\) approaches a finite positive value share the same critical exponents.

Finally, taking the ratio of Eqs.~\eqref{eq:s-probe-loss} and~\eqref{eq:s-probe-storage}, we obtain the loss tangent,
\begin{equation}
 \boxed{\tan\delta_\alpha(\omega)=\frac{J''_\alpha(\omega)}{J'_\alpha(\omega)}\simeq-\frac{\omega}{s_1}.}
 \label{eq:s-probe-tangent}
\end{equation}
Since the coupling coefficient \(R_{1,\alpha}\) cancels out, the phase lag between the applied stress and the resulting strain is also independent of the type of deformation in the low-frequency regime dominated by the first mode.

\finishsupplement

\end{document}